# Generalized Integrator-Based Flux Observation, State Estimation, and Control of AC Machine Drives: A Review

Yajie Jiang, *Member*, *IEEE*, Wei Xu, Fellow, IEEE

**Abstract—Flux linkage links electrical terminal variables, electromagnetic states, and motion in ac machine drives. Voltage-model integration is vulnerable to offsets, initial-state errors, parameter mismatch, and variable excitation frequency. This article reviews conventional and generalized integrator (GI)-based flux observation from a common voltage-model perspective. Representative real- and complex-coefficient GI structures are analyzed through normalized transfer functions, continuous-time realizations, parameter selection, and reproducible frequency- and time-domain comparisons. Induction, permanent magnet synchronous, synchronous reluctance, and linear oscillating machines illustrate the machine-dependent mapping from flux to position, speed, torque, and stroke. The review identifies limitations arising from physical observability and model uncertainty and discusses future research on physics-oriented flux reconstruction, nonstationary magnetic states, complementary information, and observer–controller design.**

## I. Introduction

Flux linkage is a fundamental electromagnetic quantity linking electrical terminal variables, magnetic states, and electromechanical energy conversion in ac machines. In current-regulated drives, flux information is implicitly incorporated into the reference frame orientation and decoupling terms of the controller, whereas in direct torque and flux control, it is explicitly employed as a feedback variable. In motion-sensorless drives, the orientation, magnitude, or temporal evolution of specific flux components provides essential information for estimating rotor position, slip frequency, speed, or displacement. Therefore, flux observation is important not only for eliminating mechanical sensors but also for improving the accuracy and robustness of the overall drive system. Direct torque control (DTC), for example, explicitly employs stator flux and electromagnetic torque as feedback variables for inverter switching control [1]–[2]. For induction machines (IMs), flux reconstruction is essential for rotor-flux-oriented control and speed estimation [3]–[4]. For synchronous machines, rotor position can be inferred from flux orientation, rotating back electromotive force (EMF), or model-dependent magnetic saliency [5]–[6]. Complementary robust predictive current control has also been investigated to improve speed and current tracking under parameter and load variations [7].

The voltage model provides a common basis for flux observation because the time derivative of the winding flux linkage can be obtained from measurable electrical quantities without explicit knowledge of mechanical speed in the stationary reference frame. Despite its conceptual simplicity, practical integration in converter-fed machine drives remains challenging. In a pure integrator, even a small dc error in the reconstructed induced voltage results in unbounded flux drift. Replacing the pure integrator with a stable first-order filter prevents unbounded drift but introduces frequency-dependent magnitude and phase errors. Moreover, the initial magnetic state cannot always be recovered from voltage and current measurements alone, while winding resistance errors and inverter voltage inaccuracies become particularly significant at low induced-voltage levels. Early compensated integration schemes were therefore developed to preserve the wideband characteristics of pure integration while limiting or estimating the accumulated errors [8]–[11]. These developments provide an important foundation for subsequent research on generalized integrators (GIs).

GIs employ resonant dynamic structures to achieve frequency-selective integration. A second-order generalized integrator (SOGI) generates a pair of in-phase and quadrature signals and enables exact steady-state integration at a prescribed frequency, a principle widely employed in grid synchronization [12]–[13]. In electric machine drives, the combination of a SOGI and a frequency-locked loop (FLL) enables the reconstruction of periodically varying flux from induced voltages without requiring the explicit magnitude and phase compensation associated with conventional low-pass filters (LPFs). However, the integration channel of a conventional SOGI still exhibits a nonzero dc gain. To address this and other limitations, various extensions have been investigated, including multiple SOGIs, dual-axis FLLs, higher order GIs, complex-coefficient filters, and nonlinear observer structures [14]–[20]. Mixed-order GI structures, orthogonal flux correction, and limit-cycle-assisted flux reconstruction offer additional approaches to mitigating offsets and improving rotor-flux estimation [21]–[23]. Further developments have increasingly emphasized the interdependence of pole placement, harmonic separation, and frequency adaptation in the design of advanced GI-based observers [24]–[25]. Nevertheless, these developments should not be interpreted as a strictly hierarchical progression, since a higher order structure does not necessarily yield superior observation performance.

Several influential review articles have established the theoretical and methodological foundations relevant to this subject. Holtz reviewed the principles and limitations of sensorless IM drives, particularly under low-frequency operating conditions [3]–[4]. Varatharajan *et al.* presented a unified projection-vector framework for flux observer-based position estimation in synchronous machine drives and evaluated the stability of different observer structures under common conditions [26]. Zhang investigated the mathematical relationships between back-EMF-based observers formulated in stationary and synchronous reference frames [27]. Chen *et al.* established a unified framework for fundamental-frequency-based sensorless estimation of ac machines [28], whereas Boldea *et al.* reviewed active-flux-based encoderless ac drives and advanced operating-point control strategies [29]. A dedicated review of phase-locked loop (PLL)- and FLL-based IM speed estimation further highlighted the importance of synchronization dynamics [30]. As summarized in Table I, these studies have substantially advanced the understanding of sensorless machine drives, predominantly from the perspectives of machine observability, active flux, projection vectors, equivalent back EMF, or phase and frequency estimation. Complementary to these perspectives, this article focuses on flux integration as a common signal reconstruction mechanism across different ac machines and examines how its dynamic characteristics affect the physical states required for feedback control.

TABLE I. REPRESENTATIVE REVIEWS AND THE SCOPE OF THIS ARTICLE

| Review | Machine | Topic | Main perspective |
| --- | --- | --- | --- |
| Holtz [3]–[4] | IM | Sensorless drives | Flux, low speed, observability |
| Wang et al. [5] | PMSM | Sensorless drives | Position estimation methods |
| Varatharajan et al. [26] | PMSM, SynRM | Flux observers | Projection-vector framework |
| Zhang [27] | PMSM, SynRM | Back-EMF observers | Reference-frame equivalence |
| Chen et al. [28] | AC machines | Fundamental-frequency estimation | Unified estimation framework |
| Boldea et al. [29] | AC machines | Active flux | Encoderless control |
| Wang et al. [30] | IM | PLL/FLL | Speed and frequency estimation |
| This review | AC machines | GI-based flux observation | Integration, realization, state estimation, control |

This article focuses on the reconstruction of periodic flux components through the voltage model in ac machine drives, including relevant model-based compensation and hybrid observation schemes. Three-phase IMs, surface-mounted and interior permanent magnet synchronous machines (SPMSMs and IPMSMs), synchronous reluctance machines (SynRMs), and permanent magnet linear oscillating machines (LOMs) are considered representative applications, rather than exclusive boundaries of the theoretical framework. Extensions to linear induction machines, traveling-field synchronous linear machines, and multiphase machines are also discussed where appropriate. The review is not intended to provide an exhaustive survey of all sensorless estimation methods, machine topologies, or inverter control algorithms. Techniques such as high-frequency signal injection, current-model observers, disturbance observers, and sliding-mode observers are discussed primarily in relation to their complementary roles, alternative estimation mechanisms, and implications for the applicability of GI-based flux observation. The main contributions of this review are summarized as follows.

1) **Fundamental limitations of conventional flux integration:** A common voltage-model formulation for ac machines is established to explain the underlying mechanisms of integration drift and the magnitude and phase errors introduced by LPF-based integration, thereby clarifying the motivation for the development of GIs.

2) **Unified analysis and realization of GIs:** Representative GI structures are analyzed and compared using normalized transfer functions, continuous-time block diagrams, pole–zero characteristics, and frequency- and time-domain responses. Reproducible parameter settings and consistent evaluation conditions are provided to facilitate comparative assessment and practical implementation.

3) **Flux-based state estimation across different ac machines:** The relationships between observed flux and machine-specific physical states are systematically examined through representative IM, PMSM, SynRM, and LOM applications, highlighting their common observation principles and distinct state reconstruction mechanisms.

4) **Implications for closed-loop control:** The propagation of flux observation errors into state estimation and control performance is analyzed, with particular attention to application-dependent sensitivities, fundamental observability limitations, and practical implementation considerations.

As illustrated in Fig. 1, the framework of this review comprises four interconnected stages: voltage modeling, generalized integration, flux-to-state mapping, and closed-loop control. The subsequent sections are organized accordingly.

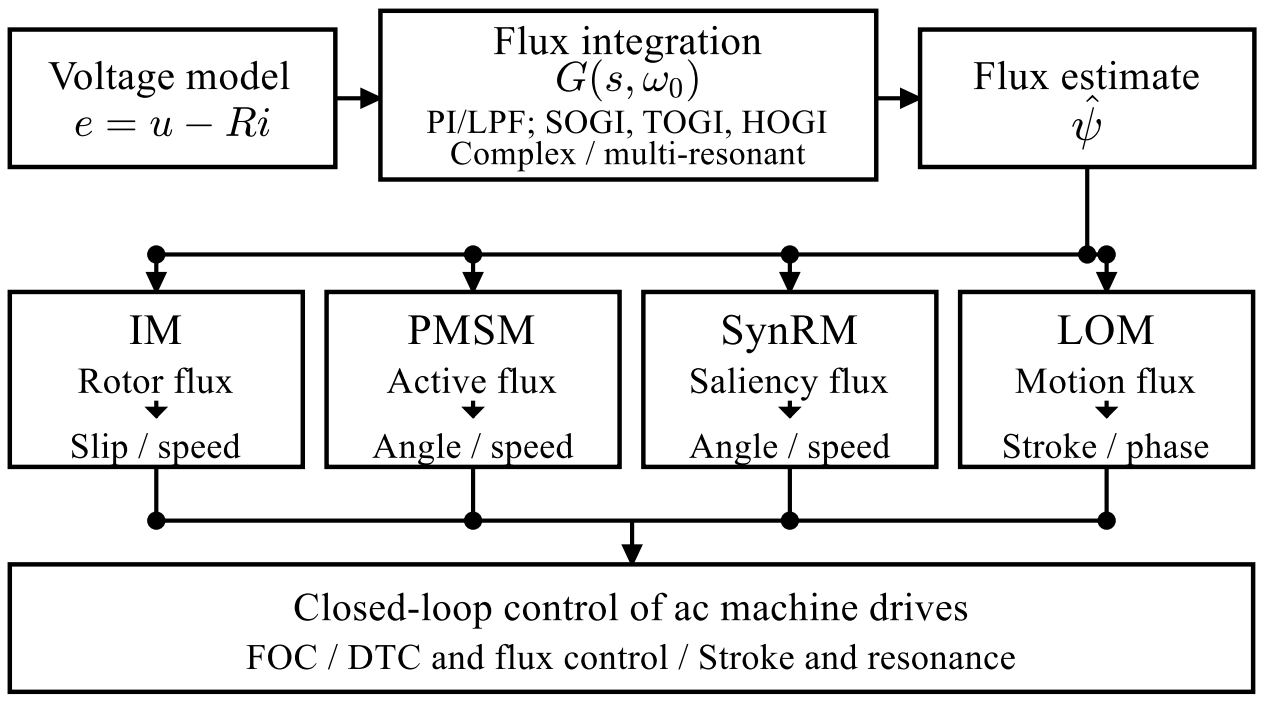

Fig. 1. Unified framework for flux observation, state estimation, and control of ac machine drives.

## II. CONVENTIONAL FLUX INTEGRATION AND ITS FUNDAMENTAL LIMITATIONS

Let $\mathbf{u}$, $\mathbf{i}$, and $\boldsymbol{\psi}$ denote the winding voltage, current, and flux linkage, respectively. In the stationary reference frame, the electrical terminal equation is expressed as

$$\mathbf{u} = \mathbf{R}\mathbf{i} + \frac{d\boldsymbol{\psi}}{dt} \tag{1}$$

where R is the winding resistance. Balanced three-phase machines use stationary $\alpha\beta$ components, whereas single-phase LOMs use scalar quantities. In general, flux depends on current, mechanical position and magnetic states:

$$\boldsymbol{\psi} = \boldsymbol{\Psi}(\mathbf{i}, q, \mathbf{z}_m; \mathbf{p}) \tag{2}$$

Here q denotes angular or linear position, zm other electromagnetic states, and p model parameters. Section IV develops the machine-specific mappings.

With induced voltage $e = u - Ri$, integration of (1) gives

$$\boldsymbol{\psi}(t) = \boldsymbol{\psi}(0) + \int_0^t \mathbf{e}(\tau) d\tau \tag{3}$$

In inverter-fed drives, applied voltage and resistance estimates are imperfect. To first order, the induced-voltage error is

$$\tilde{\mathbf{e}} = \mathbf{e} + \mathbf{d}, \qquad \mathbf{d} \simeq \Delta\mathbf{u} - \Delta\mathbf{R}\mathbf{i} - \mathbf{R}\Delta\mathbf{i} + \mathbf{n} \tag{4}$$

The terms account for converter and voltage-reconstruction errors, resistance mismatch, current measurement errors, and other disturbances. Converter compensation [10], [31] and resistance adaptation [32]–[33] remain necessary when disturbances overlap the desired fundamental frequency.

Ideal integration is exact under accurate input and initialization. For an initial-state error and an input disturbance, the flux error becomes

$$\Delta\boldsymbol{\psi}(t) = \Delta\boldsymbol{\psi}(0) + \int_0^t \mathbf{d}(\tau)d\tau \tag{5}$$

A constant input error b causes a linear drift bt, while an initial-state error remains even without disturbances. At low frequency the induced voltage magnitude $\omega|\psi_1|$ decreases, making a fixed absolute voltage error relatively more significant.

A first-order low-pass filter (LPF) replaces the pole at the origin by a stable pole:

$$G_{\mathrm{L}}(s) = \frac{1}{s+\omega_c}, \qquad \omega_c > 0 \tag{6}$$

Here $\omega c$ is the cutoff angular frequency. The magnitude ratio and phase lead relative to ideal integration are

$$A_r = \frac{\omega}{\sqrt{\omega^2+\omega_c^2}}, \qquad \Delta\phi = \tan^{-1}\left(\frac{\omega_c}{\omega}\right) \tag{7}$$

A constant offset b produces a residual $b/\omega c$. Lowering the cutoff improves sinusoidal reconstruction but increases dc gain and slows recovery. Fig. 2 illustrates this tradeoff at a 10-Hz cutoff and a 50-Hz signal frequency: the magnitude ratio is 0.981 and the phase lead is 11.3°.

Compensated LPFs [9], [34] correct amplitude and phase at a known frequency but not arbitrary transients. Integrator feedback, limiting, and offset identification [8], [10]–[11], [35] provide another remedy using additional information about the flux trajectory.

A hybrid voltage/current-model observer introduces a reference flux $\psi ref$ and a positive correction gain g:

$$\dot{\hat{\psi}} = \tilde{e} + g\left(\psi_i - \hat{\psi}\right) \tag{8}$$

The voltage channel is complemented by a low-frequency reference-model channel. An accurate reference can recover dc flux, but model errors propagate through the correction channel [26], [36]–[39].

For a linear time-invariant (LTI) integration channel $G(s)$, neglecting the initial-condition terms, the estimated flux can be expressed as $\hat{\psi} = G(s)[s\psi + d]$. By defining the flux estimation error as $\Delta\psi = \hat{\psi} - \psi$, the following general error expression is obtained:

$$\Delta\psi = (sG - 1)\psi + Gd \tag{9}$$

The two terms describe reconstruction error and disturbance propagation, respectively; initial states and model-feedback errors must be considered separately.

At the target frequency, $G(j\omega_0)=1/(j\omega_0)$. Desired and erroneous voltage components at that frequency have the same gain. Thus, frequency-selective integration rejects out-of-band disturbances, but same-frequency parameter errors require complementary information.

GIs enforce ideal integration at selected frequencies while maintaining stable, realizable dynamics; Section III develops this principle.

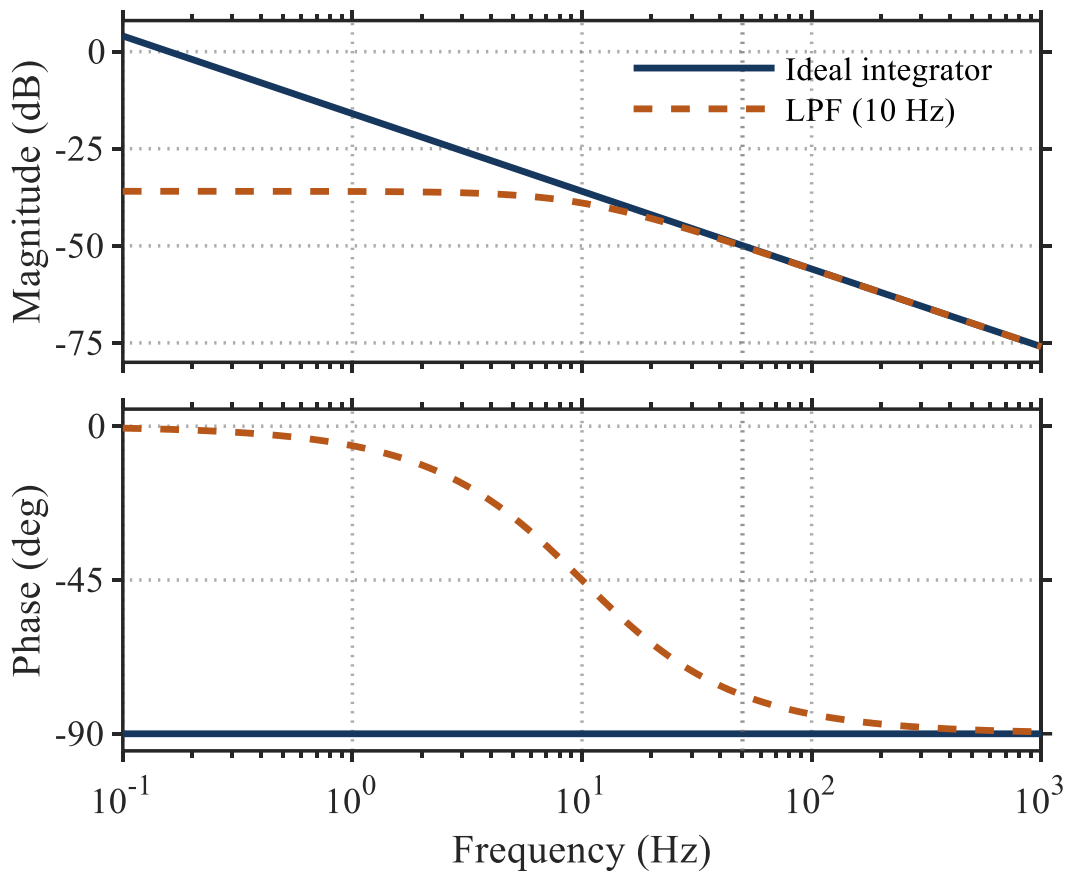

Fig. 2. Bode responses of the ideal integrator and the LPF-based integrator with a cutoff frequency of 10 Hz.

## III. UNIFIED THEORY AND IMPLEMENTATION OF GI-BASED FLUX OBSERVATION

### *A. Normalized Formulation of Generalized Integrators*

A SOGI with center angular frequency $\omega_0>0$ and gain $k>0$ has in-phase and quadrature channels

$$D_2(s) = \frac{k\omega_0 s}{s^2+k\omega_0 s+\omega_0^2}, \qquad Q_2(s) = \frac{k\omega_0^2}{s^2+k\omega_0 s+\omega_0^2} \tag{10}$$

The quadrature channel is dimensionless. Dividing it by $\omega_0$ gives the physical voltage-to-flux transfer function [12]–[13]:

$$G_2(s) = \frac{Q_2(s)}{\omega_0} = \frac{k\omega_0}{s^2+k\omega_0 s+\omega_0^2} \tag{11}$$

This channel integrates exactly at $\omega_0$, while its dc gain is $k/\omega_0$. Hence, a conventional SOGI bounds drift but leaves a steady offset [14], [16]–[17].

Define the normalized continuous-time variable and transfer function as

$$\begin{gathered} z = s/\omega_0, G(s,\omega_0) = \omega_0^{-1}H(z) \\ H(z) = N(z)/D(z) \end{gathered} \tag{12}$$

Here z is a normalized continuous-time variable, not the discrete-time transform variable; N(z) and D(z) are real polynomials.

The flux reconstruction transfer function is defined as $T(z) = zH(z)$, which characterizes the transmission of the actual flux to the estimated flux. Accordingly, $S(z) = 1 - T(z)$ characterizes the deviation from ideal flux reconstruction. In contrast, $H(z)/\omega_0$ describes the propagation of induced-voltage disturbances into the estimated flux. Based on these definitions, (9) can be rewritten as

$$\Delta\psi = -S(z)\psi + \omega_0^{-1}H(z)d \tag{13}$$

For a real-coefficient rational transfer function with no poles at the prescribed frequency, exact steady-state integration requires $H(j) = -j$ and $H(-j) = j$. Accordingly, the polynomial $D(z) - zN(z)$ must have zeros at $z = \pm j$. This condition leads to the following polynomial relationship:

$$\begin{gathered} D(z) = zN(z) + (z^2+1)P(z) \\ H(z) = \frac{N(z)}{zN(z)+(z^2+1)P(z)} \end{gathered} \tag{14}$$

P(z) is a real polynomial.

Equation (14) enforces exact fundamental integration when the denominator is nonzero at $\pm j$. Stability and properness are separate requirements. For stable dc rejection, $N(0)=0$ and $D(0) \neq 0$.

He et al. addressed GI synthesis and pole placement [24]. Equation (14) provides a common analysis of the structures here; Figs. 3–6 give their continuous-time realizations.

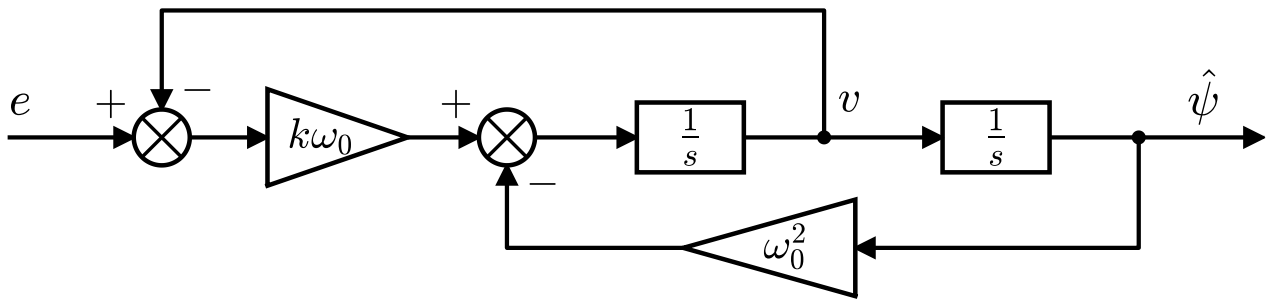

Fig. 3. Continuous-time block diagram of the SOGI in (11).

## *B. Evolution and Classification of Generalized Integrator Structures*

A representative third-order GI (TOGI-A) introduces a bias-estimation feedback state:

$$H_{3a}(z) = \frac{kz}{z^3+(k+c)z^2+z+c} \tag{15}$$

For $k,c>0$, (15) is stable, has zero dc gain, and retains exact fundamental integration. A related TOGIFO was demonstrated for PMSM drives [17].

A second TOGI (TOGI-B) associated with an enhanced FLL [40] has the form

$$H_{3b}(z) = \frac{Kz(1-z)}{(z^2+Kz+1)(z+1)}, \qquad K > 0 \tag{16}$$

For $K>0$, this structure is stable and integrates exactly at the center frequency, but has a right-half-plane zero at $z=1$. Comparing its linear channel does not evaluate the complete enhanced FLL.

Two coupled second-order modules give a representative fourth-order GI:

$$H_4(z) = \frac{abz}{z^4+az^3+(2+ab)z^2+az+1}, \quad a,b > 0 \tag{17}$$

SOIFO and in-loop filtering observers [16], [41] can yield (17) under fixed-frequency conditions; the complete nonlinear and adaptive implementations are not necessarily equivalent. Related structures estimate LOM stroke [42]–[43].

Higher order structures add pole–zero design freedom or resonant stages [18], [20], [25], [44].

Multi-resonant GIs separate prescribed frequencies through harmonic decoupling; this approach originated in grid synchronization [45] and has been applied to IM flux estimation [14]–[15]. Desired physical flux harmonics should be distinguished from converter-related disturbances.

Nonlinear flux feedback and frequency adaptation [44], [46]–[47] require analysis beyond the fixed-frequency LTI channels (11), (15)–(17).

Figs. 3–6 implement the continuous-time state equations below with induced voltage as input and estimated flux as output. Rotating machines can use identical real-coefficient channels on both stationary axes.

*1) SOGI:* Let $v$ denote the in-phase voltage state and $\hat{\psi}$ the flux state. The continuous-time realization is $\dot{v} = k\omega_0(e - v) - \omega_0^2\hat{\psi}$ and $\dot{\hat{\psi}} = v$. Consequently, $v/e = D_2(s)$ and $\hat{\psi}/e = G_2(s)$. Fig. 3 illustrates the two integrators and two negative-feedback paths.

TOGI-A: A bias-estimation state $\mathrm{d_b}$ (V) is added to the SOGI error path. Define $\varepsilon = e - v - d_b$. The realization is $\dot{v} = k\omega_0\varepsilon - \omega_0^2\hat{\psi}$, $\dot{\hat{\psi}} = v$, and $\dot{d}_b = c\omega_0\varepsilon$. With a constant input offset, the stable steady-state solution satisfies $d_b = e$ and $v = \hat{\psi} = 0$. The corresponding transfer function is $G_{3a}(s) = H_{3a}(s/\omega_0)/\omega_0$, consistent with (15) and Fig. 4.

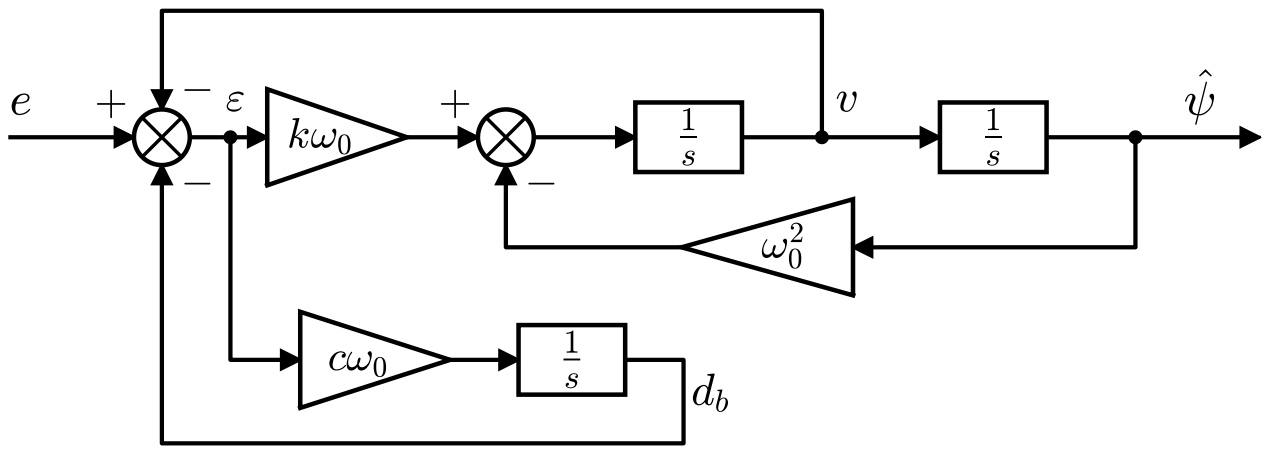

Fig. 4. Continuous-time block diagram of TOGI-A in (15), with an additional bias-estimation feedback loop.

TOGI-B: First use the in-phase SOGI channel of Fig. 3 with gain $K$ and internal flux state $\psi_1$, i.e., $\dot{v} = K\omega_0(e - v) - \omega_0^2\psi_1$, $\dot{\psi}_1 = v$. Add a voltage state $w$ satisfying $\dot{w} = \omega_0(v - w)$. The output is $\hat{\psi} = (2w - v)/\omega_0$. The additional all-pass channel satisfies $(2w - v)/v = (\omega_0 - s)/(s + \omega_0)$, yielding (16). Fig. 5 shows the three-state implementation. Its zeros and high-frequency attenuation differ from TOGI-A.

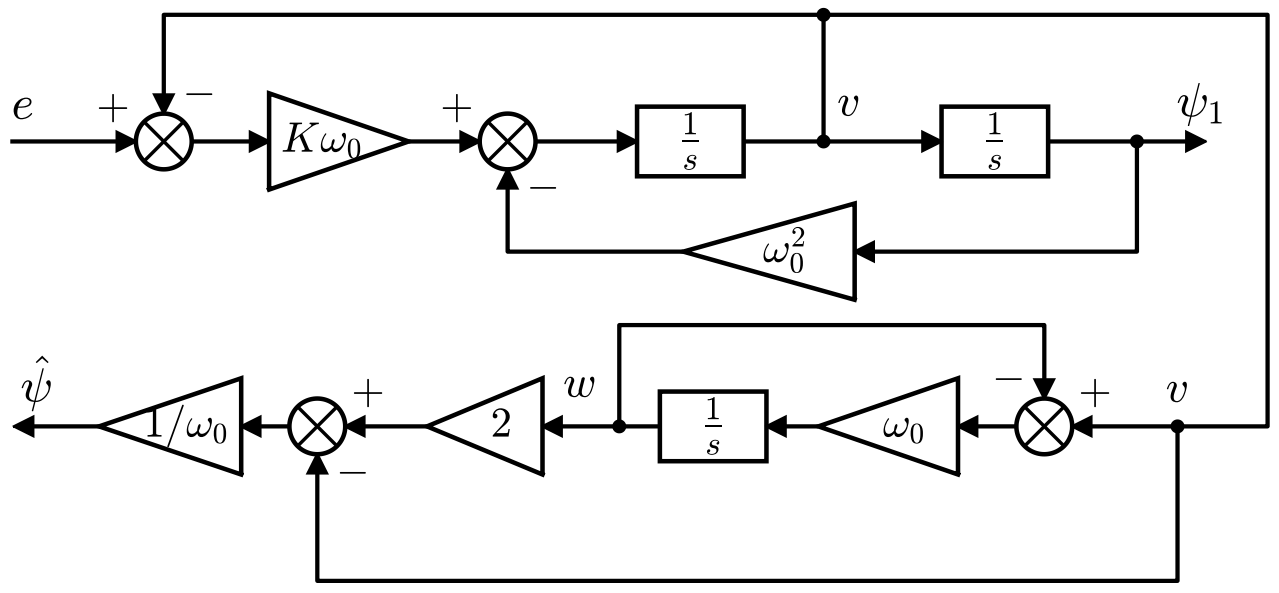

Fig. 5. Continuous-time block diagram of TOGI-B in (16), cascading the in-phase SOGI channel and an all-pass channel.

Fourth-Order GI: Introduce flux states $q_1$ and $q_2$ and voltage states $v_1$ and $v_2$. The integration branches satisfy $\dot{q}_1 = v_1$ and $\dot{q}_2 = v_2$, whereas $\dot{v}_1 = a\omega_0(e - v_1 - v_2) - \omega_0^2 q_1$ and $\dot{v}_2 = b\omega_0 v_1 - \omega_0^2 q_2$. The output is $\hat{\psi} = q_2$. The coupled realization in Fig. 6 yields (17).

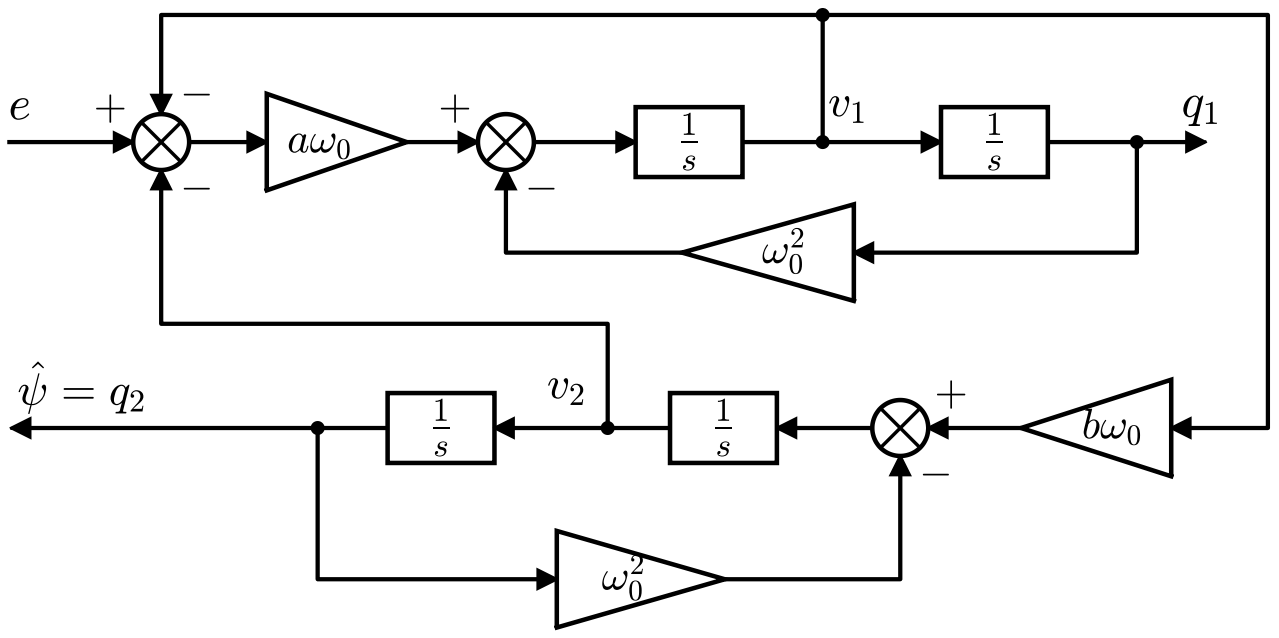

Fig. 6. Continuous-time block diagram of the fourth-order GI in (17), with two coupled integration stages.

*5) Fifth- and Higher Order GIs:* Higher order structures can be constructed by adding resonant stages or modifying the pole–zero configuration. As an illustrative five-state realization, a SOGI in-phase channel with gain $k_5 > 0$ can be cascaded ahead of the TOGI-A input, yielding $H_5(z) = H_{3a}(z)k_5z/(z^2 + k_5z + 1)$. This example retains exact integration at the center frequency and a dc zero, but changes the group delay. It illustrates the cascade mechanism rather than reproducing the complete observers reported in [18], [20], [25].

*6) Complex-Coefficient GIs:* For rotating machines, a complex space vector $e = e_\alpha + je_\beta$ provides additional information on the direction of rotation [19], [48]. To illustrate frequency-direction selectivity, consider $H_C(z) = -a_c^2z/(z + a_c - j)^2$, where $a_c > 0$. This example satisfies $H_C(j) = -j$ and $H_C(0) = 0$ and contains a repeated stable pole at $z = -a_c + j$ . At the reverse frequency, the magnitude is $|H_C(-j)| = a_c^2/(a_c^2 + 4)$. The continuous-time realization is $\dot{y} = \omega_0[(-a_c + j)y + a_ce]$, $\dot{w} = \omega_0[(-a_c + j)w + a_cy]$, and $\hat{\psi} = [-a_cy + (a_c - j)w]/\omega_0$. The conjugate structure can be used for reverse rotation. Fig. 7 presents an equivalent real-vector realization of the second-order complex-coefficient flux observer (SCFO) reported in [19], in which bias-estimation feedback and signed frequency are employed for flux reconstruction. The analytical example above explains frequency-shifted poles and direction selectivity; it is not the original SCFO in [19] and is not included in Table III.

*7) Multi-resonant GIs:* Let $\omega_h$ denote the $h$ th target frequency and $v_h$ the corresponding SOGI in-phase output. The input to this channel is $e_h = e - \sum_{l \neq h} v_l$. Each channel is realized by $v_h = D_{2,h}(s)e_h$ and $\hat{\psi}_h = G_{2,h}(s)e_h$ [14], [45]. The controller can use the fundamental flux linkage alone or combine the reconstructed harmonics as required. Practical designs must also consider inter-channel coupling and stability under frequency scheduling. Fig. 8 illustrates the multi-resonant decoupling network.

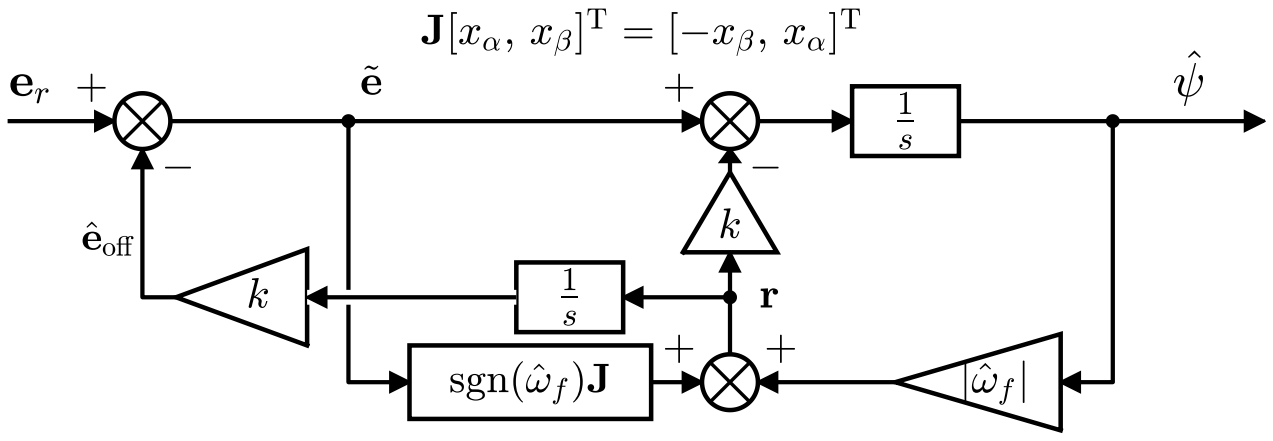

Fig. 7. Equivalent real-vector realization of the SCFO for induction machines, redrawn from [19, Fig. 1]. The rotation matrix J implements cross-axis coupling.

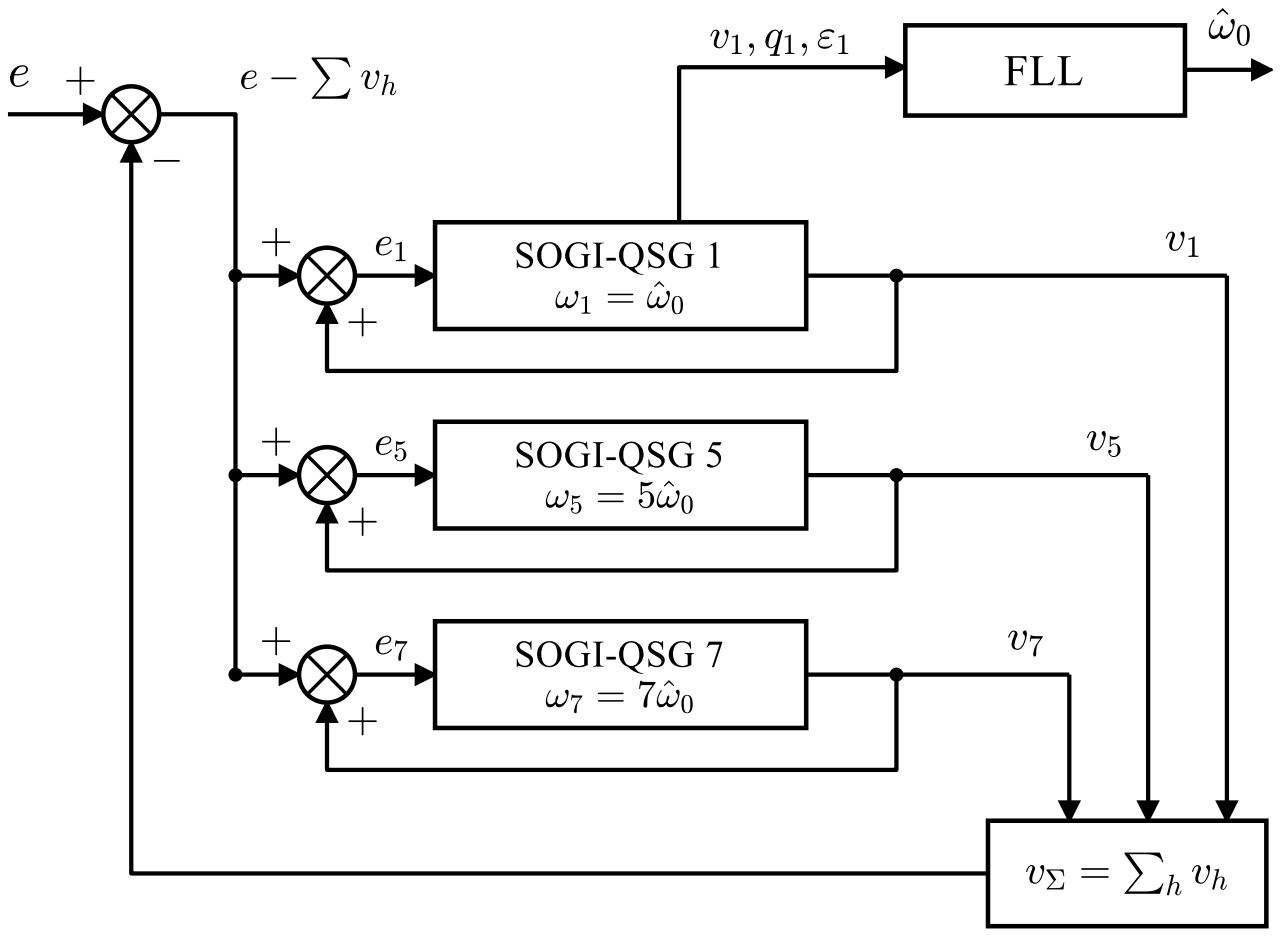

Fig. 8. Representative three-channel multi-resonant SOGI-FLL with cross-harmonic decoupling (harmonic orders 1, 5, and 7), adapted from [45, Fig. 8]. An IM drive application is reported in [14].

TABLE II. REPRESENTATIVE GIS AND STRUCTURAL CHARACTERISTICS

| Structure | No. of states[1] | DC gain[2] | Main characteristics |
| --- | --- | --- | --- |
| Pure integrator | 1 | Unbounded | Ideal integration at nonzero frequencies; (3) |
| LPF | 1 | $1/\tilde{\omega}c$ | Leaky integration; (6) |
| SOGI | 2 | k | Fundamental; (11), Fig. 3 |
| TOGI-A | 3 | 0 | Fundamental, bias feedback; (15) |
| TOGI-B | 3 | 0 | Fundamental, all-pass cascade; (16) |
| Fourth-order GI | 4 | 0 | Fundamental; (17), Fig. 6 |
| Fifth-order example | 5 | 0 | Fundamental, cascaded in-phase channel |
| Complex-coefficient example | 2 complex / 4 real | 0 | Positive-frequency selection; illustrative model |
| Multiresonant GI | 2 per channel | Structure dependent | Multiple frequencies; Fig. 8 |

Notes: [1] Minimum state count per scalar channel or state count of the realization given here, excluding FLL/PLL states. [2] Normalized dc gain $H(0)$, where $\widetilde{\omega}_c = \omega_c/\omega_0$. The physical voltage-to-flux disturbance gain is $H(0)/\omega_0$.

## *C. Frequency-Domain Characteristics, Pole Placement, and Performance Comparison*

Let $r = \omega/\omega_0$ denote the normalized frequency. The flux reconstruction transfer function is $T(jr) = jrH(jr)$ . To establish a common basis for comparison, the frequency band $B = [0.9,1.1]$ around the center frequency is considered, and two performance indices are defined as

$$J_\psi = \sup_{r \in \mathcal{B}} |jrH(jr) - 1|, \qquad J_d = \sup_{r \geq 0} |H(jr)| \tag{18}$$

The first index quantifies the maximum complex relative flux reconstruction error within a ±10% frequency mismatch, accounting for both amplitude and phase deviations. The second index represents the maximum normalized voltage-disturbance gain. The dc gain, fifth- and seventh-order harmonic gains, and pole decay rate $\alpha = -\max_i \mathrm{Re}(p_i)$ are also evaluated, where $p_i$ denotes the normalized poles. To match the local phase variation around the center frequency, the normalized group delay is used as the parameter-matching criterion:

$$\tau_g^* = -\left.\frac{d\arg T(jr)}{dr}\right|_{r=1} \tag{19}$$

The physical group delay and pole decay rate are $\tau_g^*/\omega_0$ and $\omega_0\alpha$, respectively. Thus, identical normalized indices do not necessarily imply identical physical settling times at different excitation frequencies.

The high-frequency attenuation of $H(z) = N_m(z)/D_n(z)$ is determined by its relative degree $n - m$, rather than solely by the denominator order. The asymptotic slopes of the SOGI, TOGI-A, TOGI-B, and fourth-order GI are −40, −40, −20, and −60 dB/decade, respectively. However, the actual fifth- and seventh-order harmonic gains depend on the complete pole–zero configuration. Moreover, the transfer of physical flux harmonics is governed by $T(jh)$ rather than $H(jh)$; the two differ by a factor of $jh$. Therefore, it is necessary to distinguish an additional induced-voltage disturbance from a physical flux harmonic that is to be reconstructed.

For the SOGI, TOGI-A, TOGI-B, and fourth-order GI, the common conditions $T(j) = 1$ and $\tau_g^* = \sqrt{2}$ are imposed,

yielding $k = b = \sqrt{2}$ and $K = 2/(\sqrt{2} - 1)$. The parameter $c$ of TOGI-A is scanned over [0.01, 10], and $a$ of the fourth-order GI over [0.01, 20], using 1000 logarithmically spaced values for each. The configuration maximizing the slowest pole decay rate is selected. The frequency responses are evaluated at zero and 200001 logarithmically spaced frequency ratios from $10^{-5}$ to $10^{3}$. The mismatch index is calculated from 20001 linearly spaced points over [0.9, 1.1]. The LPF uses a normalized cutoff frequency of 0.2; neither the pure integrator nor the LPF is subject to the group-delay matching condition.

TABLE III. NORMALIZED PERFORMANCE AND PARAMETERS UNDER COMMON COMPARISON CONDITIONS

| Method and parameters | H(0) / Jd | α | 5th/7th (dB) | Jψ (%) |
| --- | --- | --- | --- | --- |
| Pure integrator | ∞ / ∞ | 0 | −13.98/−16.90 | 0 |
| LPF: $\tilde{\omega}c = 0.2$ | 5/5 | 0.200 | −13.99/−16.91 | 21.69 |
| SOGI: k = √2 | 1.414/1.414 | 0.707 | −24.96/−30.80 | 14.76 |
| TOGI-A: k = √2; c = 0.221486 | 0/1.696 | 0.543 | −25.07/−30.85 | 15.77 |
| TOGI-B: K = 4.828427 | 0/1.000 | 0.217 | −2.98/−4.80 | 17.34 |
| Fourth-order: b = √2; a = 5.656014 | 0/1.612 | 0.414 | −25.76/−33.65 | 14.86 |

Notes: The fifth- and seventh-order harmonic gains are $20\log_{10}|H(jh)|$. $J_\psi$ denotes the complex relative flux reconstruction error. The pure integrator has no finite gain at $r = 0$ and is not BIBO stable; its zero decay rate refers to the pole at the origin. The LPF is an unmatched reference.

For TOGI-A, the maximum disturbance gain increases from approximately 1.489 at $c = 0.05$ to 1.997 at $c = 0.5$ and 3.502 at $c = 2$. The corresponding pole decay rates are 0.054, 0.225, and 0.060, respectively. Thus, increasing the bias-feedback gain does not necessarily accelerate the observer response. The maximum decay rate obtained from the parameter sweep is approximately 0.543 at $c \simeq 0.2215$. Within $r \in [0.9,1.1]$, the maximum value of $|T(jr) - 1|$ increases from approximately 14.9% at $c = 0.05$ to 18.4% at $c = 0.5$ and 53.1% at $c = 2$. This complex relative error illustrates the compromise between bias rejection dynamics and robustness to frequency mismatch.

If the bias-feedback gain $c$ of TOGI-A is too small, the slow pole approaches the origin; excessively large values can also reduce the decay rate. For the prescribed $k = \sqrt{2}$, continuous parameter optimization gives $c \approx 0.221148$ and a decay rate of approximately 0.545121. The near-optimal value obtained from the discrete parameter sweep is listed in Table III. This result is specific to the criterion of maximizing the decay rate of the slowest pole.

For the fourth-order GI, when $a = 4b$, the normalized denominator can be factorized as $(z^2 + 2bz + 1)^2$. With $b = \sqrt{2}$, the poles are $-\sqrt{2} \pm 1$, each with multiplicity two, giving a decay rate of approximately 0.414214.

Reducing $a$ can improve higher order harmonic attenuation but may move the poles closer to the imaginary axis and increase the local disturbance gain. For example, at $a = 0.1$, the fifth-order harmonic gain is −58.17 dB, but the maximum disturbance gain is 4.56, and the decay rate is only 0.020. At $a \approx 5.656$, the corresponding values are −25.76 dB, 1.612, and 0.414. Parameter selection should therefore account for both frequency- and time-domain characteristics. Fig. 9 shows the parameter sweeps for these two structures; the peaks correspond to the configurations that maximize the selected slowest-pole decay rate.

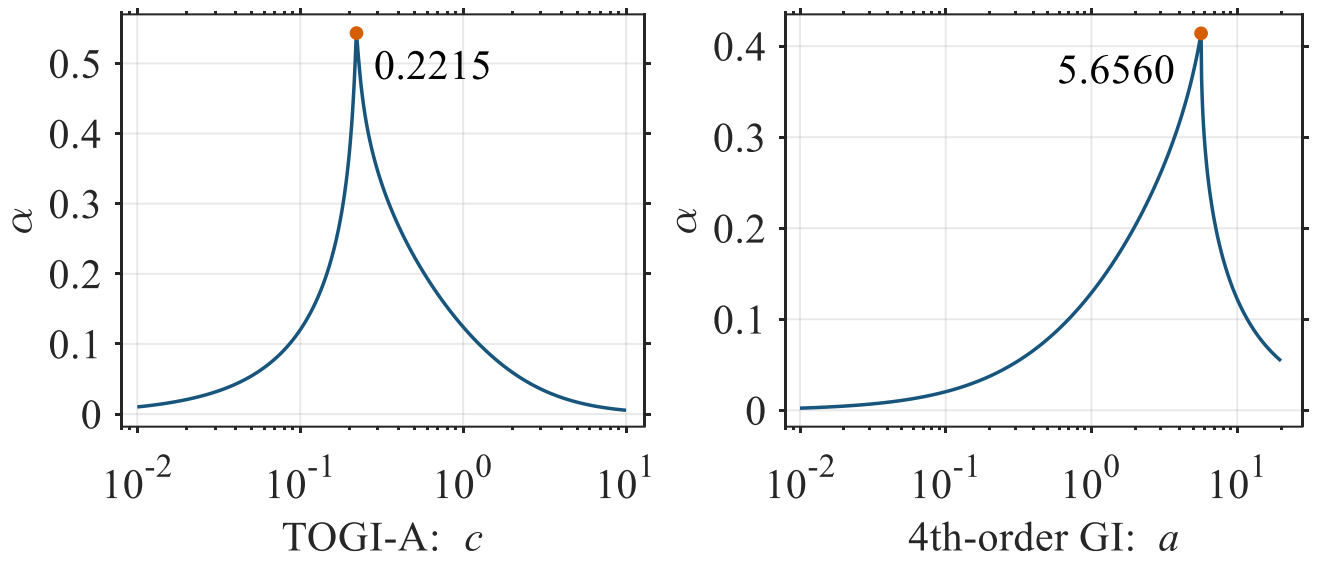

Fig. 9. Calculated normalized pole decay rates of TOGI-A and the fourth-order GI versus their respective free parameters. Markers indicate the selected settings in Table III.

Table III shows that the SOGI has the largest decay rate but finite dc gain. TOGI-A and the fourth-order GI reject dc offsets and attenuate harmonics with comparable near-frequency accuracy. TOGI-B has lower peak gain but weaker high-frequency attenuation and slower recovery. These results compare linear channels, not complete adaptive drives.

Frequency mismatch can be assessed directly using the normalized flux reconstruction transfer function $T$. Let $r$ denote the ratio of the actual frequency to the center frequency. The flux magnitude ratio is $|T(jr)|$, and the phase error is $\arg T(jr)$. These quantities provide a more direct indication of flux estimation accuracy than the Bode plots of the integration channel $H$ alone.

Figs. 10 and 11 compare induced-voltage disturbance gain and physical-flux reconstruction, respectively. Figs. 12 and 13 test bias recovery and harmonic rejection.

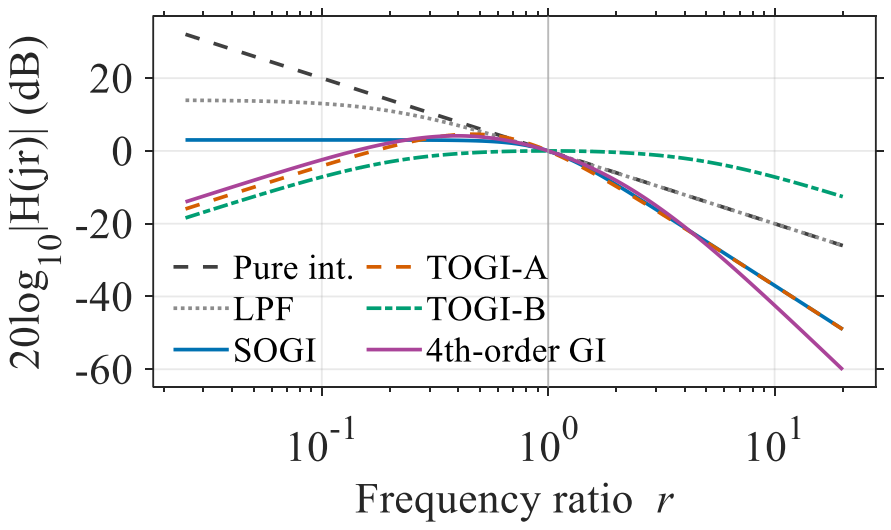

Fig. 10. Frequency-domain comparison of the normalized induced-voltage disturbance gain $H$ (calculated).

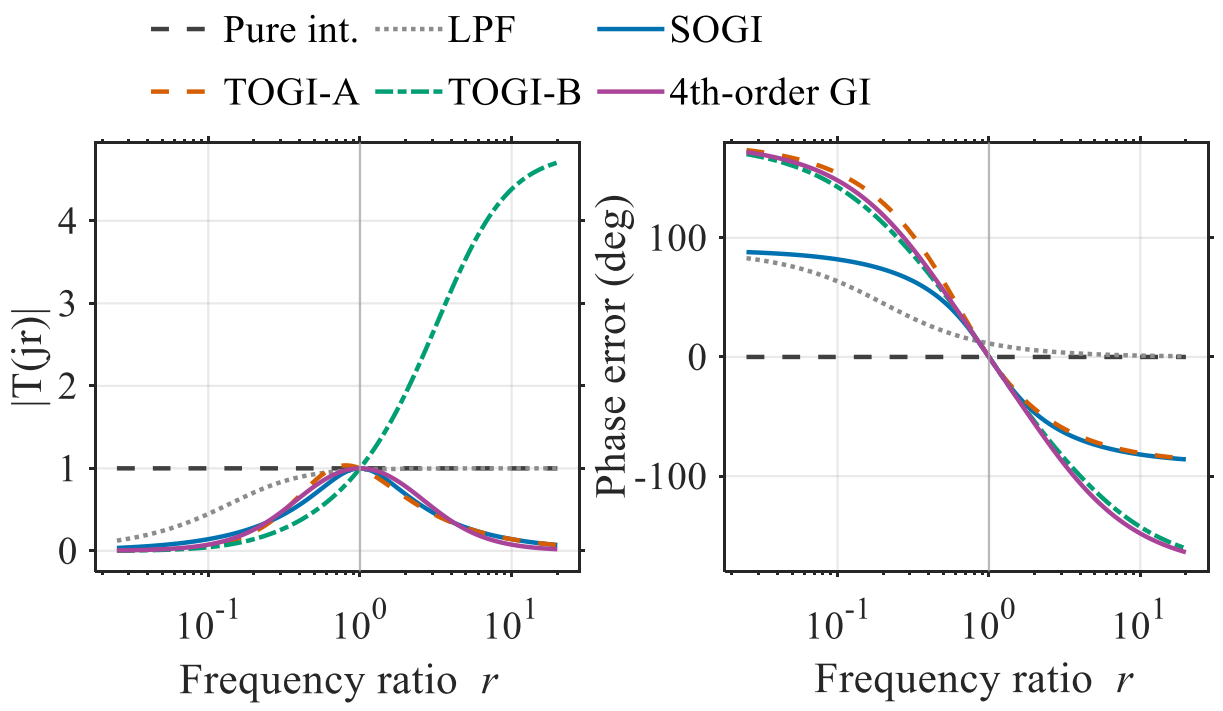

Fig. 11. Magnitude and phase responses of the flux reconstruction channel $T$ (calculated).

All fixed-frequency tests use Table III, 50 Hz, zero incremental initial states, a 1-s duration and a 50-μs step. Sinusoidal inputs are linearly interpolated; the bias is held piecewise constant. In Fig. 12, a 0.2-V bias at 0.2 s produces 160 mWb at 1 s for pure integration, and steady residuals of 3.183 and 0.900 mWb for the LPF and SOGI. The higher-order channels converge to zero bias error.

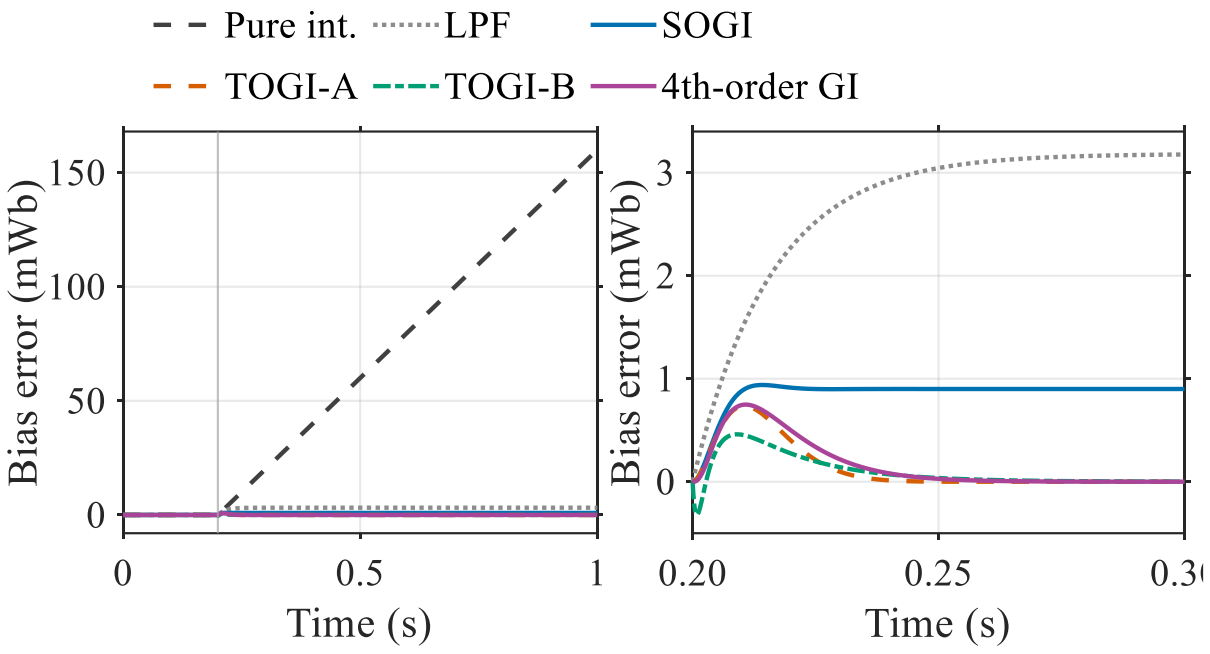

Fig. 12. Calculated incremental flux error due to a 0.2-V bias applied at 0.2 s: full response (top) and stable-observer recovery (bottom).

Fig. 13 uses fifth- and seventh-order cosine voltage disturbances (1 and 0.7 V, zero initial phase). Over 0.8–1.0 s, the respective rms errors for SOGI, TOGI-A, TOGI-B and the fourth-order GI are 0.135, 0.133, 1.835 and 0.120 mWb, consistent with Fig. 10.

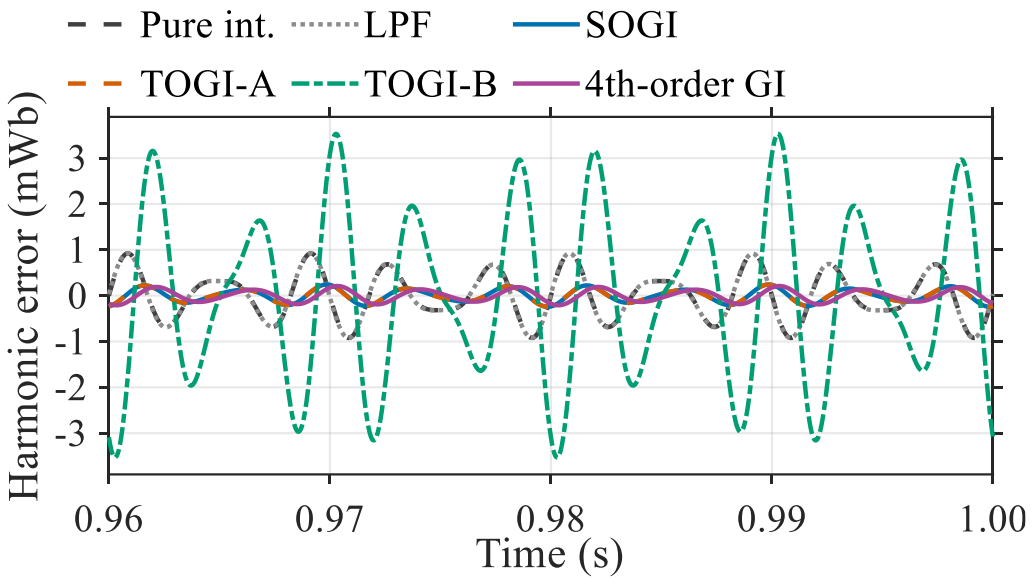

Fig. 13. Calculated incremental flux error under fifth- and seventh-order induced-voltage disturbances (final two fundamental periods).

### *D. Frequency Adaptation and Digital Implementation*

An FLL tunes the GI center frequency from the resonator error, whereas a PLL tracks phase and frequency. For an IM, flux frequency requires slip compensation to obtain mechanical speed; a synchronous machine uses electrical rotor frequency in steady state, and an LOM uses oscillation frequency. Adaptive methods are discussed in [15], [20], [25], [30], [40], [46], [49].

As a representative continuous-time implementation, consider a single-phase SOGI-FLL with the in-phase estimate $v$, quadrature voltage $q = \omega_0\hat{\psi}$, and error $\varepsilon = e - v$. A normalized frequency update law is $\dot{\omega}_0 = -\gamma\varepsilon q/(v^2 + q^2 + \epsilon)$, where $\gamma > 0$ is the frequency adaptation gain and $\epsilon > 0$ prevents division by zero at low signal amplitudes. When the frequency reaches either prescribed bound and the update tends to move it farther outside the range, the outward update is disabled. Substituting the updated positive center frequency into the continuous-time SOGI equations in Fig. 3 yields the representative SOGI-FLL structure shown in Fig. 14. With this sign convention, an input frequency above the center frequency produces a negative mean product of the error and quadrature signal, thereby increasing the center frequency. This example illustrates the basic implementation rather than reproducing the enhanced FLLs reported in individual studies.

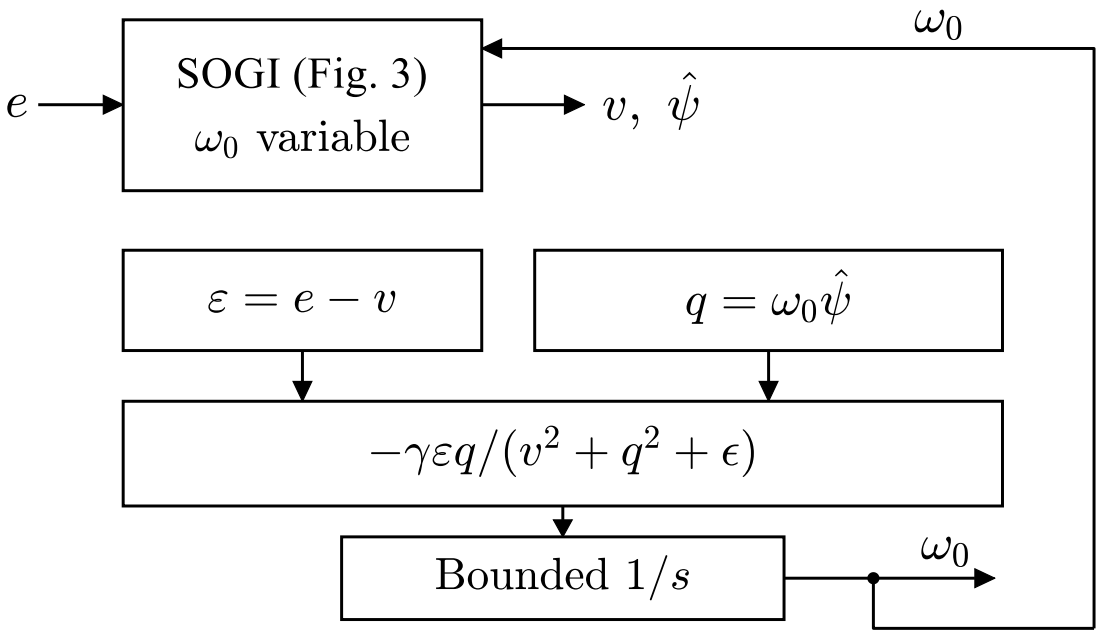

Fig. 14. Continuous-time realization of the representative SOGI-FLL. Repeated signal names indicate connections; frequency integration is bounded as described in the text.

Frequency bounds, initialization, amplitude normalization, and reversal handling must be specified. As excitation frequency decreases, physical GI bandwidth decreases; fixed-frequency stability does not prove stability of an adaptive observer.

The continuous-time state equations can be discretized directly for digital implementation. For a fixed-frequency comparison, the bilinear transformation $s = C(1 - \zeta^{-1})/(1 + \zeta^{-1})$ can be employed with the prewarping coefficient $C = \omega_0/\tan(\omega_0 T_s/2)$ to preserve the response at the prescribed frequency. For a time-varying center frequency, one straightforward implementation updates both the states and frequency at each sampling instant. However, forward-Euler stability depends on the step size and pole locations and cannot be inferred from continuous-time stability alone.

Sampling, PWM and computation delays introduce additional phase errors; finite precision and adaptive updates can destabilize higher-order structures. Digital GI implementations [19]–[20], [41]–[42] and direct discrete-time flux observers [50] are complementary approaches.

The frequency adaptation test in Fig. 15 uses $e = 10\cos\theta$ V with $\dot{\theta} = 2\pi f(t)$. The input frequency is 50 Hz during 0–0.2 s, increases linearly to 60 Hz during 0.2–0.7 s, and remains at 60 Hz until 1 s. The SOGI gain is $k = \sqrt{2}$, the initial center frequency is 50 Hz, $\gamma = 1.4 \times 10^4$ rad/s$^2$, and $\epsilon = 0.01$ V$^2$. The frequency is limited to 5–100 Hz, and the voltage and flux states are initialized to zero. A fourth-order Runge–Kutta method with a fixed step size of 50 µs is used, with frequency clamping after each step. The estimated frequencies at 0.7 and 1 s are 59.256 and 59.9999 Hz, respectively. This test verifies positive-frequency tracking only; an additional mechanism is required to determine the direction of rotation. The prewarped bilinear transformation preserves the response at the prescribed frequency but does not compensate for actual sampling and PWM delays.

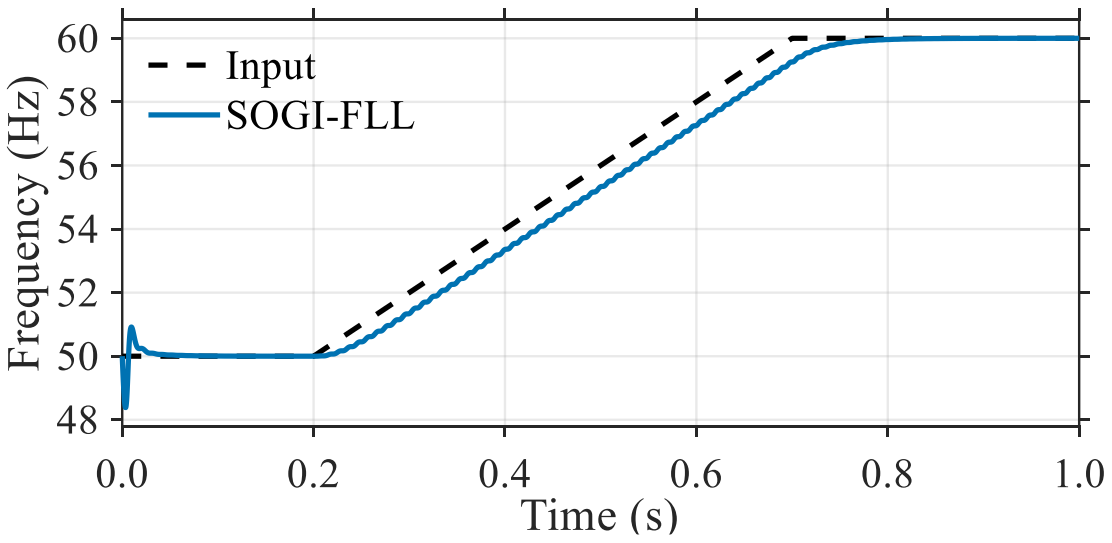

Fig. 15. Estimated response of the SOGI-FLL to a prescribed frequency variation from 50 to 60 Hz (calculated).

## IV. FLUX OBSERVATION AND STATE ESTIMATION IN AC MACHINE DRIVES

Section III establishes the common integration channel; this section examines its machine-dependent mapping to physical states. Unless otherwise stated, linear magnetic models and amplitude-invariant Clarke/Park transformations are used.

### *A. Induction Machines*

For a symmetrical IM with a linear T-equivalent circuit,

$$\boldsymbol{\psi}_s = L_s\mathbf{i}_s + L_m\mathbf{i}_r, \qquad \boldsymbol{\psi}_r = L_m\mathbf{i}_s + L_r\mathbf{i}_r \tag{20}$$

where $L_s$, $L_r$, and $L_m$ denote the stator, rotor, and mutual inductances, respectively. Eliminating the rotor current, which is generally not directly measurable, yields

$$\boldsymbol{\psi}_r = \frac{L_r}{L_m}(\boldsymbol{\psi}_s - \sigma L_s\mathbf{i}_s), \qquad \sigma = 1 - \frac{L_m^2}{L_s L_r} \tag{21}$$

The quantity $\boldsymbol{\psi}_a = \boldsymbol{\psi}_s - \sigma L_s\mathbf{i}_s = (L_m/L_r)\boldsymbol{\psi}_r$ is proportional to the rotor flux linkage. Its direction provides the reference for rotor-flux-oriented control, whereas its magnitude determines the relationship between the torque-producing current and electromagnetic torque. This relationship connects conventional rotor flux estimation with the active-flux concept [3], [28], [51].

Two voltage-model-based approaches can be employed to reconstruct the rotor flux. The first integrates the stator induced voltage $\mathbf{e}_s = \mathbf{u}_s - R_s\mathbf{i}_s$ and subsequently compensates for the leakage flux. The second integrates the equivalent rotor-flux-induced voltage by accounting for the derivative of the leakage flux. These approaches are equivalent under ideal integration and consistent initial conditions. With frequency-selective GIs, however, their transient and harmonic responses generally differ because $sG(s) \neq 1$ outside the prescribed integration frequency. Direct differentiation of the measured current in the second approach also introduces noise sensitivity.

The short-circuited rotor satisfies $\dot{\boldsymbol{\psi}}_r = -R_r\mathbf{i}_r + \omega_{r,e}\mathbf{J}\boldsymbol{\psi}_r$, where $\omega_{r,e}$ is the rotor electrical speed and $\mathbf{J}$ denotes a 90° rotation matrix. In the rotor-flux-oriented reference frame, the electrical slip frequency and mechanical angular speed are obtained as

$$\omega_{\mathrm{sl}} = \frac{R_r L_m}{L_r}\frac{i_{sq}}{\Psi_r}, \qquad \omega_m = \frac{\omega_s - \omega_{\mathrm{sl}}}{p} \tag{22}$$

where $\Psi_r$ is the rotor flux magnitude, $i_{sq}$ is the torque-producing stator current component, and $p$ is the number of pole pairs. The frequency $\omega_s$ denotes the rotational angular frequency of the rotor flux vector and coincides with the fundamental stator electrical frequency in sinusoidal steady state. Unlike synchronous machines, an IM cannot determine mechanical speed simply by dividing the PLL or FLL frequency by $p$; slip compensation and accurate rotor parameters are required.

For nonzero $i_{sq}$ and $\omega_{\mathrm{sl}}$, the relative slip estimation error is approximated by

$$\frac{\Delta\omega_{\mathrm{sl}}}{\omega_{\mathrm{sl}}} \simeq \frac{\Delta R_r}{R_r} + \frac{\Delta L_m}{L_m} - \frac{\Delta L_r}{L_r} + \frac{\Delta i_{sq}}{i_{sq}} - \frac{\Delta\Psi_r}{\Psi_r} \tag{23}$$

Flux magnitude, orientation, and rotor resistance affect speed estimation. GI-based voltage models can also serve as MRAS reference models [52]; the speed adaptation law must be evaluated separately.

The MSOGI-FLL [14], dual SOGIs [15], and complex-coefficient SCFO with stator resistance adaptation [19] illustrate complementary bias rejection and tracking. Resistance and offset compensation [32]–[35] address errors not necessarily rejected by frequency selectivity.

Low mechanical speed is distinct from low electrical frequency. At zero stator frequency during regeneration, terminal signals may not contain sufficient state information [4], [53]. Signal injection [54]–[55] and model compensation [11], [56] supply complementary information.

Fig. 16 illustrates the SCFO drive and stator resistance adaptation [19]. A PLL on estimated rotor flux gives orientation and frequency; (22) supplies mechanical speed. A voltage-model FLL tracks its input, which need not follow the rotor-flux frequency during transients.

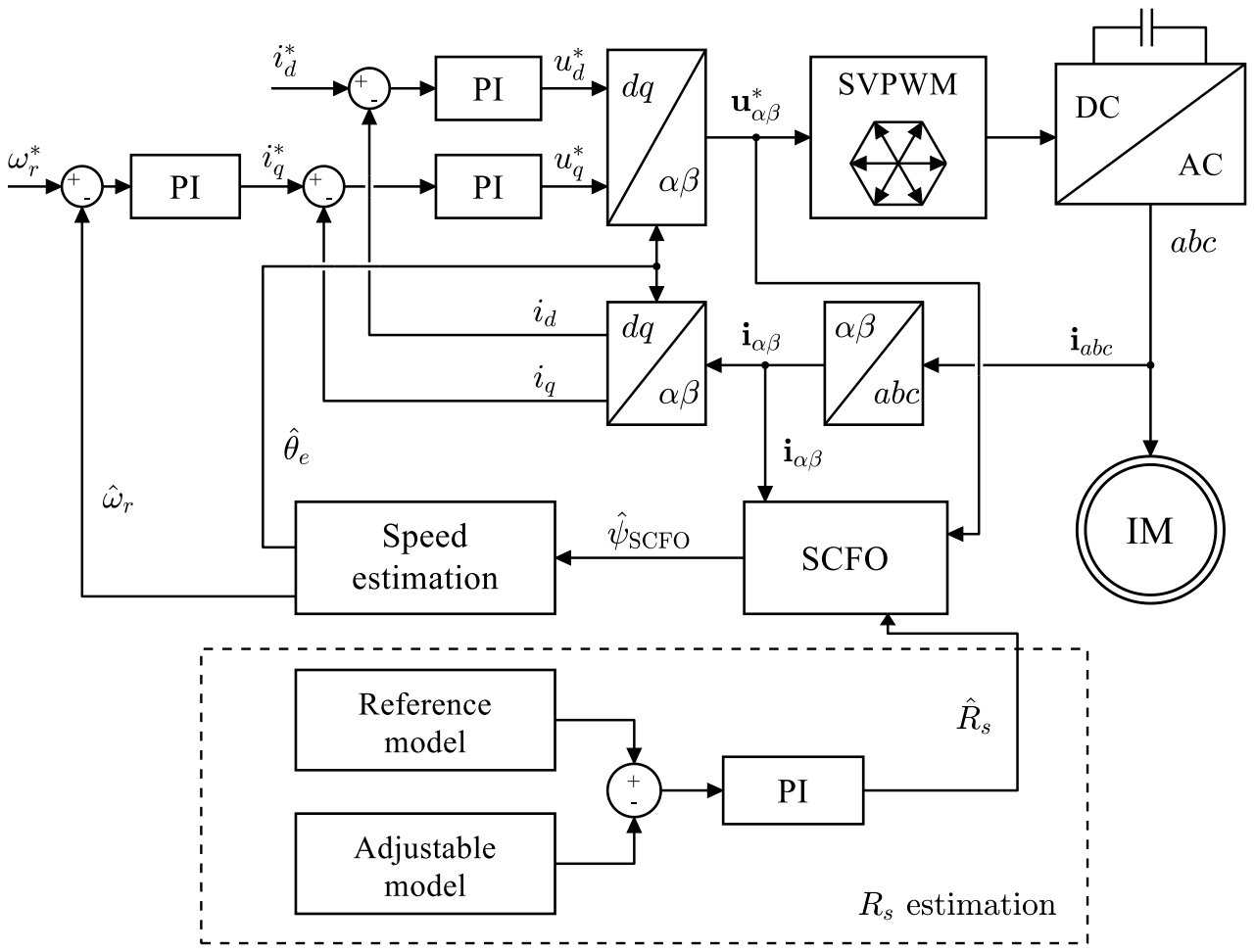

Fig. 16. SCFO-based speed-sensorless IM drive incorporating online stator resistance estimation. Reproduced from [19, Fig. 6].

Fig. 17 shows the experimental IM speed estimate at 600 r/min without load [19]. Increasing dc voltage offsets from 1 to 2 V causes larger oscillations with a conventional CFO; the SCFO substantially attenuates them after recovery.

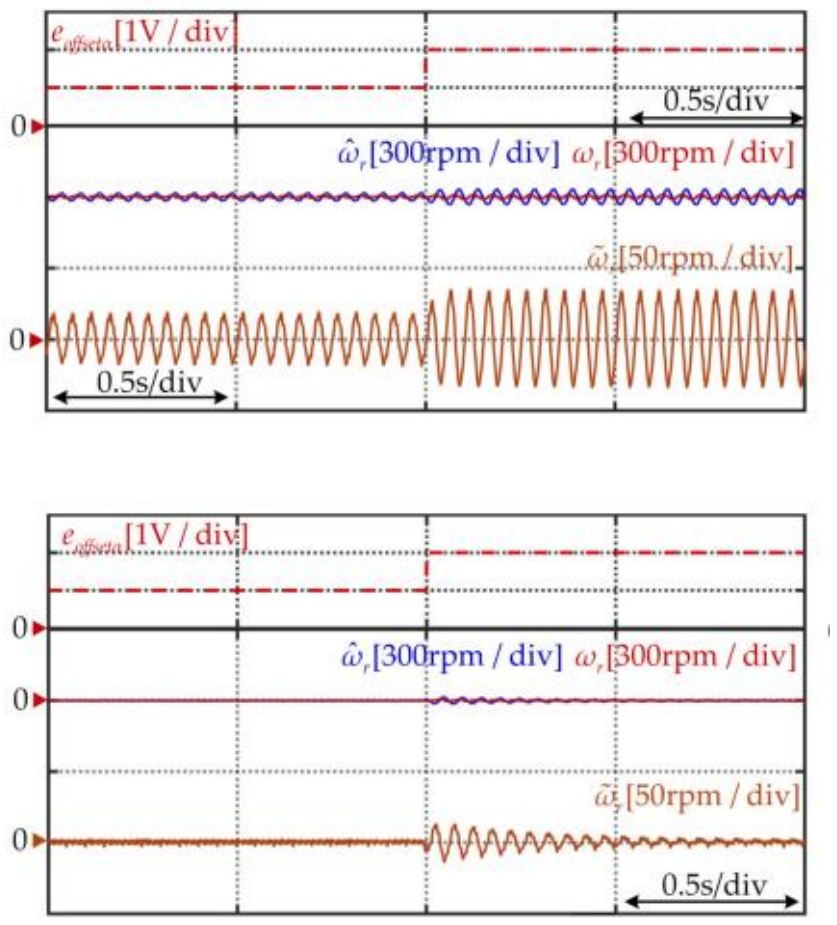

Fig. 17. Speed estimation under dc voltage offsets: conventional CFO (top) and SCFO (bottom). Adapted from [19], Figs. 7(a) and 8(a)], retaining the speed-related waveforms.

### *B. Permanent Magnet Synchronous Machines*

For a linear PMSM with the d-axis aligned with the PM flux,

$$\psi_d = L_d i_d + \psi_f, \qquad \psi_q = L_q i_q \tag{24}$$

where $L_d$ and $L_q$ are the $d$- and $q$-axis inductances, respectively, and $\psi_f$ is the permanent magnet flux linkage. With $\mathbf{R}(\theta_e)$ denoting the rotation matrix from the rotor to stationary reference frame, $\boldsymbol{\psi}_s = \mathbf{R}(\theta_e)[\psi_d, \psi_q]^{\mathrm{T}}$. The active flux linkage [51], [57] is defined as

$$\boldsymbol{\psi}_a = \boldsymbol{\psi}_s - L_q \mathbf{i}_s = \Psi_a [\cos\theta_e, \sin\theta_e]^{\mathrm{T}}$$

$$\Psi_a = \psi_f + (L_d - L_q) i_d \tag{25}$$

For an SPMSM, active flux ideally equals PM flux; for an IPMSM it also includes saliency-dependent current flux. Its direction gives the rotor angle when its magnitude is nonzero and sign is known; a sign reversal introduces a π ambiguity. A PLL estimates speed without direct angle differentiation [27], [57]–[59].

Subtracting Lq i from the integrated stator flux or integrating the corresponding compensated induced voltage is equivalent under ideal integration and consistent initialization. It differs during GI transients; direct current differentiation also amplifies noise.

To examine position error propagation, define the radial unit vector $\mathbf{n} = [\cos\theta_e, \sin\theta_e]^{\mathrm{T}}$ and tangential unit vector $\mathbf{t} = \mathbf{J}\mathbf{n}$. The active-flux error is decomposed as $\Delta\boldsymbol{\psi}_a = \Delta\psi_{\parallel}\mathbf{n} + \Delta\psi_{\perp}\mathbf{t}$. For small perturbations and $\Psi_a > 0$,

$$\Delta\Psi_a \simeq \Delta\psi_{\parallel}, \qquad \Delta\theta_e \simeq \frac{\Delta\psi_{\perp}}{\Psi_a} \tag{26}$$

Radial error mainly changes magnitude, whereas tangential error determines the first-order position error. A smaller active-flux vector is more sensitive, and field weakening of the total stator flux need not reduce active-flux magnitude.

SOIFO and TOGIFO [16]–[17], fifth-order and enhanced HOGI structures [18], [20], [25], TOGI-EFLL [40], and limit-cycle observers [44] target offsets, harmonics and tracking. Nonlinear/adaptive observers [37], [47], [60]–[61] and Kalman filters [62] offer complementary state estimation, not necessarily GI implementations.

Parameter adaptation [39], [63]–[65] and saliency injection [66]–[68] address model errors and low-speed information deficiency. Third-harmonic EMF [69]–[70] can carry position information. Recent full-speed IPMSM methods use generalized-integral observers to separate fundamental and injected high-frequency EMF [71]–[72].

Fig. 18 shows two stationary-frame GIs, inductive flux subtraction, and a PLL on the active-flux vector. Mechanical speed is electrical speed divided by pole pairs.

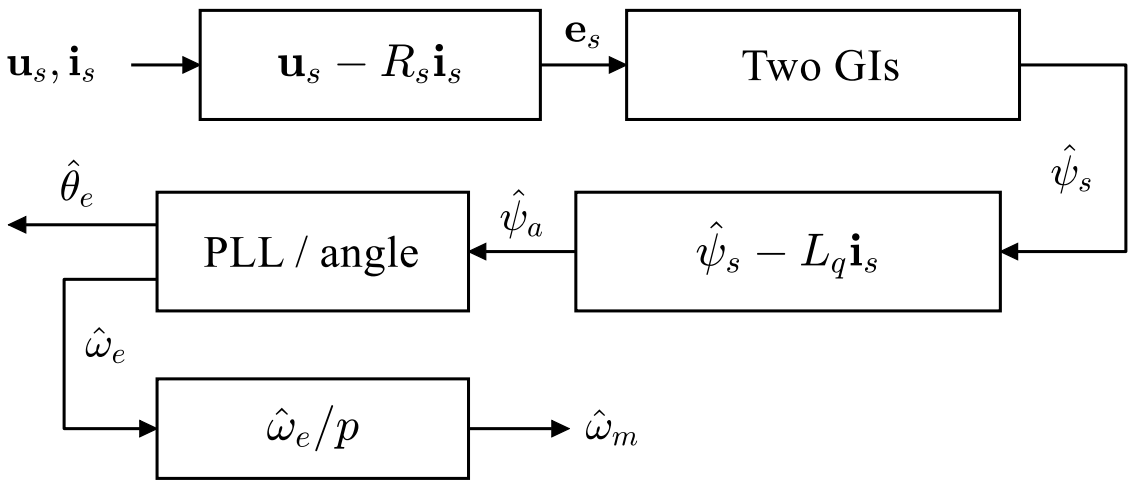

Fig. 18. Representative voltage-model GI-based active-flux reconstruction and PLL interface for PMSM position and speed estimation.

Fig. 19 illustrates reported rotor flux trajectories at 1200 r/min [73], with local departures from the reference circle. These are application-specific results, not the matched benchmark of Table III.

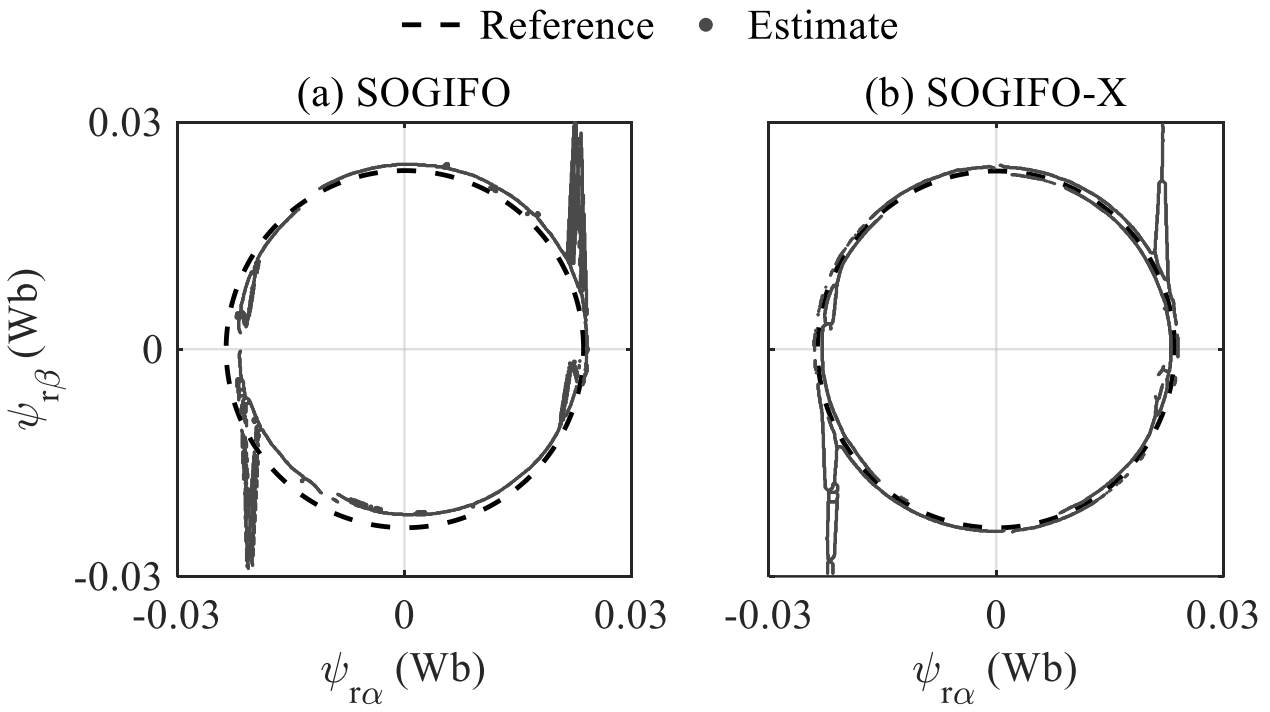

Fig. 19. Estimated PMSM rotor flux trajectories at 1200 r/min: (a) SOGIFO and (b) SOGIFO-X. Digitized from [73, Figs. 14(c) and 14(d)]; estimates are extracted trace points, and dashed circles are fitted to the published reference contours.

### *C. Synchronous Reluctance Machines*

A linear SynRM is a synchronous machine with zero PM flux:

$$\boldsymbol{\psi}_a = (L_d - L_q) i_d \mathbf{n}, \qquad T_e = 3/2\, p (L_d - L_q) i_d i_q \tag{27}$$

Its active-flux direction yields rotor orientation with known sign and nonzero magnitude. Weak excitation and low frequency limit voltage-model estimation, regardless of GI order.

Saturation and cross-saturation require nonlinear flux maps; apparent and differential inductances govern different relationships. Hybrid flux observers project voltage/current-model residuals into a position-error signal [26], [38], [74]. Recent SynRM studies combine dynamic saturation models with SOGI-assisted estimation [75] or use identified decoupled magnetic models to correct flux estimates [76].

A hybrid SOGI-FLL was applied to fault-tolerant dual three-phase SynRM control [77]. Hybrid active-flux and injection methods [78]–[80] and direct flux control [81]–[83] provide related solutions, not all GI-based.

Fig. 20 gives a hybrid observer architecture with the voltage-model integrator and a nonlinear current model. Replacing that integrator by a GI requires reassessment of the correction-loop dynamics.

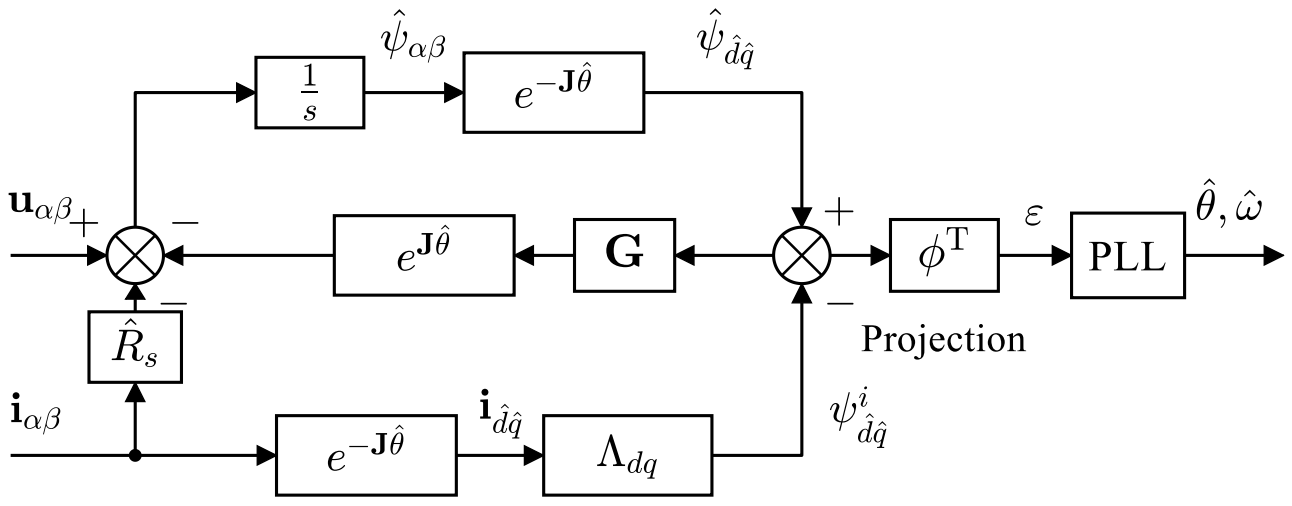

Fig. 20. Hybrid flux observer, position-error projection vector, and PLL for synchronous machine position estimation, redrawn from [26, Fig. 1]. The voltage-model channel retains the conventional integrator.

### *D. Linear Oscillating Machines*

Single-phase LOMs for compressors [84]–[85] reverse velocity each half-cycle; the GI frequency is the oscillation frequency, not instantaneous velocity. For constant inductance and a linear motion-flux relation,

$$\psi = Li + K_e x + \psi_0, \qquad u = Ri + L\frac{di}{dt} + K_e \dot{x}, \tag{28}$$

where $x$ is the mover displacement, $K_e$ is the back-EMF coefficient, and $\psi_0$ is a reference flux offset. With the electromagnetic force $F_e = K_t i$, the mechanical model is

$$M\ddot{x} + B\dot{x} + K_s x = K_t i + F_l \tag{29}$$

Here m, B and K represent moving mass, damping and equivalent stiffness; the additional signed load force can be nonlinear. Equation (29) is a local approximation.

The motion-induced back-EMF $e_m = K_e\dot{x}$ can be obtained by subtracting the resistive and inductive voltage drops, or using a dynamic back-EMF observer to avoid direct current differentiation. For $K_e \neq 0$, the periodic displacement and velocity estimates are

$$\hat{x}_{\mathrm{ac}} = \frac{1}{K_e}G(s)\hat{e}_m, \qquad \hat{v} = \hat{e}_m/K_e \tag{30}$$

A scalar LOM estimate supplies displacement magnitude and phase rather than a rotating-vector angle. For sinusoidal displacement of amplitude X, peak-to-peak stroke is 2X. Publications may instead report single-sided amplitude [86]–[88]; the convention must be specified.

Sliding-mode EMF estimation with subsequent GI-based integration supports stroke control [89]–[91]. Resonance tracking combines displacement phase and current or force [43], [92].

At a 0.2-A dc current offset on a 120-W compressor, [42] reported mean displacement errors of 1.368 and 0.301 mm for SOGI and HOGI at the 5-mm reference setting (Fig. 21). This demonstrates improved disturbance rejection, not absolute-position observability.

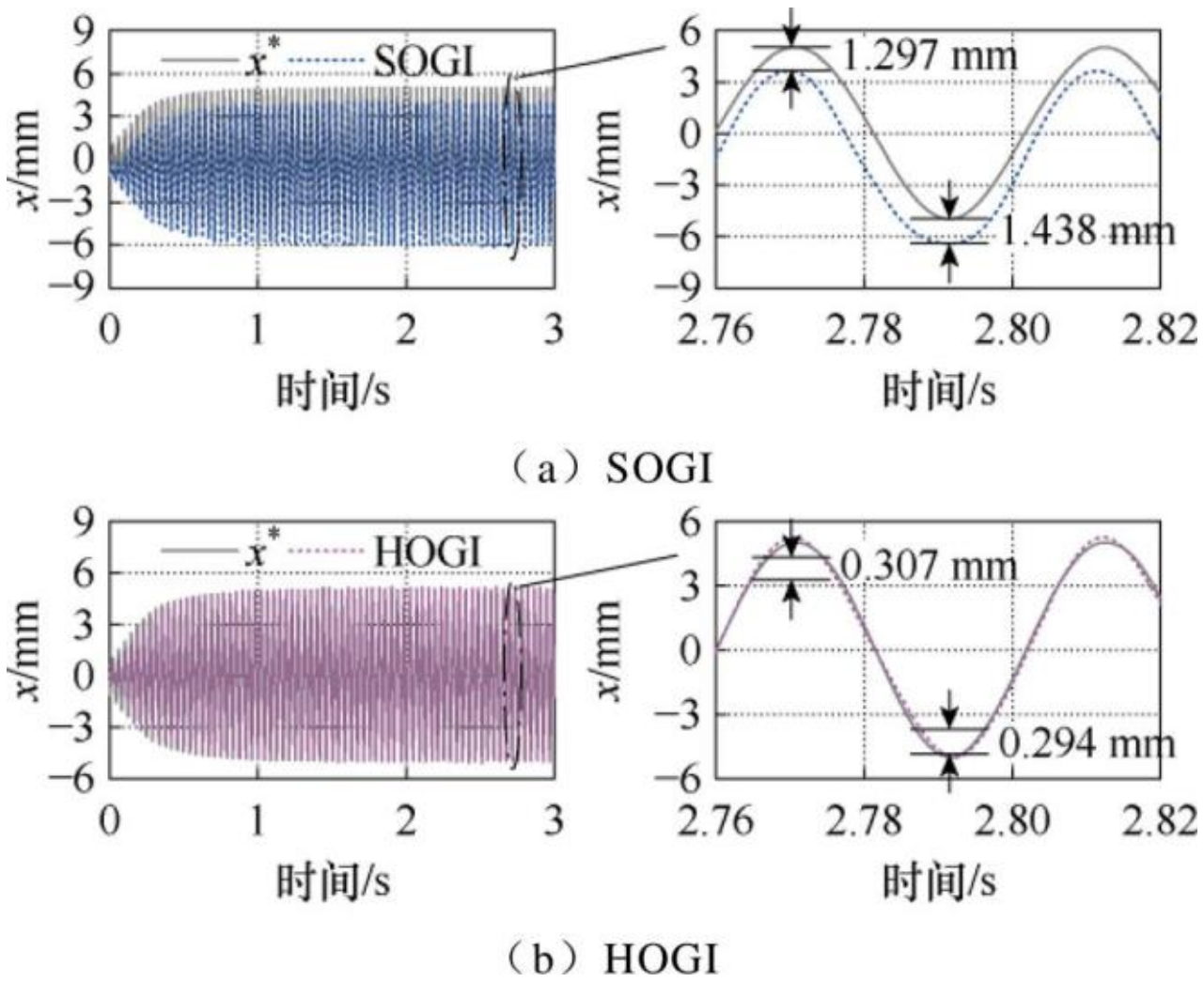

Fig. 21. Experimental displacement observation of an LOM under a 0.2-A dc current measurement offset: (a) SOGI and (b) HOGI. Reproduced from [42], Fig. 10] (horizontal axis: time in seconds).

Consider a more general displacement trajectory $x(t) = x_0 + X\sin(\omega t + \phi)$. Its motion-induced back-EMF is

$$e_m(t) = K_e\omega X\cos(\omega t + \phi) \tag{31}$$

Constant mean displacement is absent from (31). A GI can reconstruct periodic stroke but not the absolute displacement endpoints without independent initial, position-dependent magnetic, equilibrium, or sensing information.

Motion flux can be reconstructed by integrating terminal induced voltage and subtracting inductive flux, or by first estimating motion-induced EMF. As in rotating machines, the channels differ outside the exact integration frequency.

## *E. Other AC Machine Topologies and Unified State Error Propagation*

Traveling-field linear machines extend the rotating-machine mapping through pole pitch, with additional slip compensation for induction machines. Finite-length and multiphase machines require end-effect, position-dependent and subspace models; integration alone does not resolve these effects [77].

Table IV summarizes the machine-dependent mapping. Flux errors affect IM slip/speed, synchronous rotor angle, or LOM displacement and phase differently.

As an example, consider a positive-sequence fundamental flux vector of magnitude $\Psi_a$, an additive complex dc offset $b$, and a harmonic component $A_h e^{jh\theta}$. For small disturbances, the resulting angle error is approximated by

$$\Delta\theta \simeq \mathrm{Im}\left\{\frac{b}{\Psi_a}e^{-j\theta} + \frac{A_h}{\Psi_a}e^{j(h-1)\theta}\right\} \tag{32}$$

Signed harmonic order distinguishes sequence components. A dc flux offset causes fundamental angle ripple; a negative-sequence fundamental yields second-order ripple, and the negative fifth/positive seventh harmonics give sixth-order ripple. In LOMs, flux errors directly affect displacement.

Fig. 22 tests common 50-Hz prescribed trajectories, each initialized at its sinusoidal steady state. A 0.2-V dc offset is applied at 0.2 s to the α-axis or scalar LOM input. Table III parameters and a 50-μs step are used; total state errors are evaluated over 0.8–0.98 s. These calculated results are not closed-loop experiments.

The prescribed benchmark parameters (not actual machine ratings) are: IM, $L_s = L_r = 90$ mH, $L_m = 80$ mH, $R_s = 0.8\ \Omega$, $R_r = 0.6\ \Omega$, $\Psi_r = 0.12$ Wb, and 2-Hz slip frequency, with currents obtained from the steady-state model; PMSM, $\psi_f = 0.08$ Wb, $L_d = 4$ mH, $L_q = 7$ mH, $R_s = 0.3\ \Omega$, and $i_d = -2$ A, $i_q = 4$ A; SynRM, $L_d = 12$ mH, $L_q = 4$ mH, $R_s = 0.4\ \Omega$, and $i_d = 4$ A, $i_q = 3$ A; LOM, displacement amplitude 5 mm, $K_e = 20$ V/(m/s), $L = 20$ mH, $R = 1.2\ \Omega$, and current amplitude 2 A, with sinusoidal displacement and cosinusoidal current. All rotating machines use positive-sequence 50-Hz trajectories.

The SOGI results can be understood directly from its dc gain: the 0.2-V offset produces a stationary flux error $b_0 = 0.2\sqrt{2}/(2\pi \times 50) = 0.900$ mWb. For a rotating flux vector of amplitude $\Psi_a$, a small stationary offset gives an rms angle error of approximately $b_0/(\sqrt{2}\Psi_a)$ rad. The target flux amplitudes for the IM, PMSM, and SynRM are 0.1067, 0.086, and 0.032 Wb, respectively, giving 0.342, 0.424, and 1.140 degrees. The smaller flux vector is thus more sensitive to the same voltage error. For the LOM, the offset causes a mean displacement error $b_0/K_e = 0.045$ mm but essentially no peak-to-peak stroke error. The selected third- and fourth-order GIs converge to negligible errors in this prescribed fixed-frequency test. Offset rejection restores the periodic component; it does not reveal unknown absolute mean position.

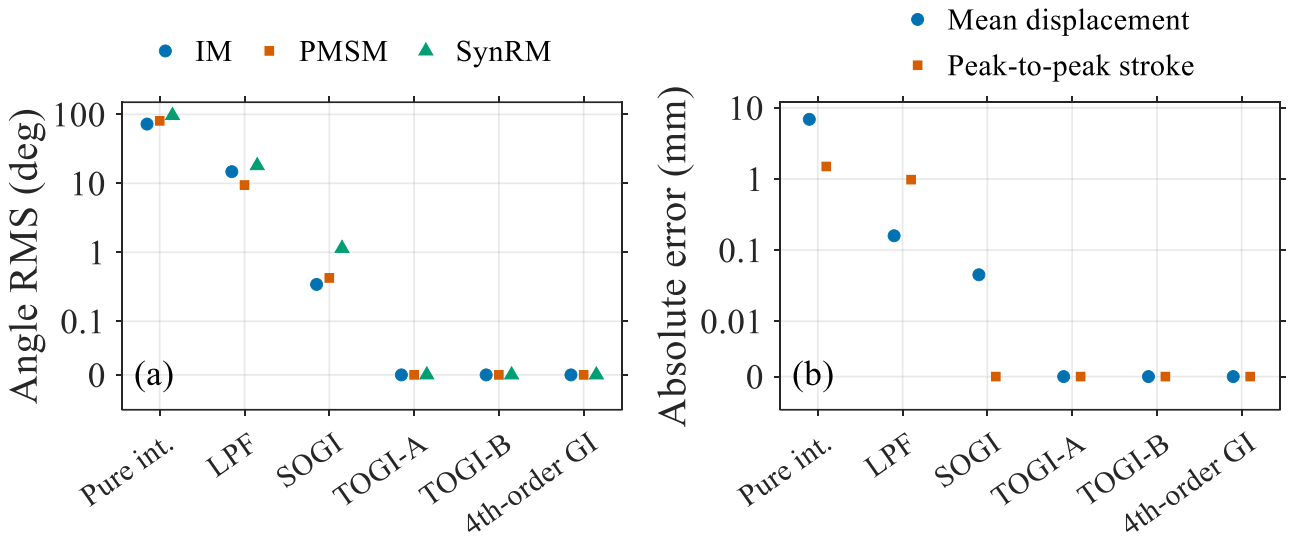

Fig. 22. Calculated total state estimation errors under a common voltage-offset test: (a) rms angle errors of rotating machines and (b) absolute mean displacement and peak-to-peak stroke errors of the LOM. Symmetric logarithmic scales retain zero; values below $10^{-8}$ in the plotted units are shown as zero.

TABLE IV. FLUX OBSERVATION, STATE RECONSTRUCTION, AND CONTROL INTERFACES OF REPRESENTATIVE AC MACHINES

| Type | Target flux | Estimated states | Control objective |
|---|---|---|---|
| IM | Rotor flux | Orientation, slip, speed | Rotor-flux FOC; torque/speed |
| SPMSM | PM flux | Position, speed | Rotor-frame FOC; torque/speed |
| IPMSM | Active flux | Position, speed | FOC, torque, flux weakening |
| SynRM | Saliency-related flux | Position, speed | Reluctance torque; MTPA |
| LOM | Motion-related flux | Periodic displacement, velocity, stroke | Stroke, phase, resonance |
| Linear ac | Stator, active, or secondary flux | Position, displacement, speed | Thrust and motion control |

## V. GI-BASED CONTROL OF AC MACHINE DRIVES

### *A. Field-Oriented Control and Sensorless Vector Control*

In FOC, estimated flux orientation defines the Park transformation and the excitation/torque axes. An IM uses rotor-flux orientation, whereas synchronous machines use the rotor frame. Accuracy at constant speed does not guarantee reliable dynamic control [93]–[94]. At an MTPA operating point, the first-order torque sensitivity may vanish at fixed current magnitude, but orientation errors still affect current coupling, losses, and higher-order torque errors. IMs have additional slip and flux-magnitude error paths.

Observer, PLL/FLL, and current-loop bandwidths should be coordinated for MTPA and field weakening. Adaptive observers [49], [61], [63]–[64] and high-speed voltage compensation [95] address complementary constraints. A PLL uses the normalized estimated q-axis flux component as phase error, with a small magnitude floor. A PI regulator estimates electrical frequency and its integral estimates angle. IM speed additionally requires slip compensation (22). Fig. 23 shows sensorless PMSM FOC [73]; the applied rather than unattainable commanded voltage should feed the observer.

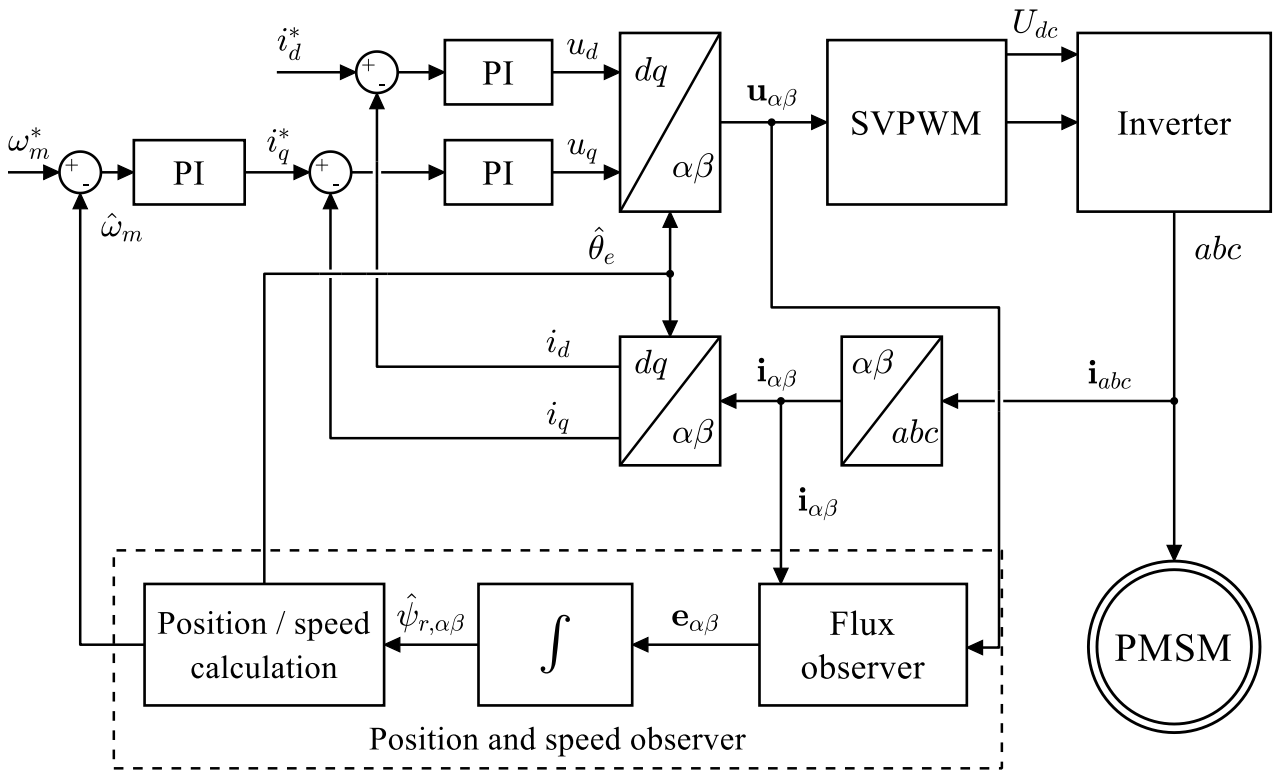

Fig. 23. Sensorless PMSM field-oriented control with flux-based position and speed estimation. Reproduced from [73, Fig. 1].

### *B. Direct Flux, Torque, and Thrust Control*

For a balanced three-phase rotating AC machine with sinusoidally distributed windings and amplitude-invariant space vectors, the electromagnetic torque is

$$T_e = 3/2\, p\left(\psi_{s\alpha} i_{s\beta} - \psi_{s\beta} i_{s\alpha}\right) \tag{33}$$

Equation (33) directly establishes the role of stator flux estimation in direct torque control (DTC), direct flux vector control, and related predictive control schemes. With accurate current measurements, the instantaneous torque estimation error and its upper bound are

$$\begin{aligned} \Delta \hat{T}_e = 3/2\, p\left(\Delta\psi_{s\alpha} i_{s\beta} - \Delta\psi_{s\beta} i_{s\alpha}\right) \\ \left|\Delta \hat{T}_e\right| \leq 3/2\, p \parallel \Delta\boldsymbol{\psi}_s \parallel\parallel \mathbf{i}_s \parallel \end{aligned} \tag{34}$$

Only the flux error perpendicular to current contributes to the instantaneous torque-estimation error. DTC [1], [36], direct torque/flux regulation [96]–[97], and direct flux vector control [82] use flux feedback. Observer delay, voltage saturation, and low-frequency trajectory distortion must be considered.

For ideal traveling-field linear machines the corresponding thrust mapping follows from electrical displacement and pole pitch; model-predictive control can employ estimated flux, current and torque/thrust in the prediction model [83].

### *C. Stroke and Resonance-Frequency Control of Linear Oscillating Machines*

In an LOM with the linear mechanical model (29), negligible additional load and sinusoidal force/velocity, the mechanical impedance is

$$\frac{F(j\omega)}{V(j\omega)} = B + j\left(M\omega - \frac{K_s}{\omega}\right) \tag{35}$$

Force and velocity are in phase at mechanical resonance. Estimated displacement regulates stroke; current/force and motion phase enable frequency adjustment [43], [87]–[90], [92].

Suppose that the estimated velocity leads the true velocity by a small phase angle $\varepsilon_v$. If the resonance controller regulates the estimated force–velocity phase difference to zero and the force phase is accurate, the actual force–velocity phase difference is $\varepsilon_v$. Linearizing (35) about $\omega_n$ gives

$$\left.\frac{d\arg(F/V)}{d\omega}\right|_{\omega_n} = \frac{2M}{B}, \qquad \Delta\omega_n \simeq \frac{B}{2M}\varepsilon_v \tag{36}$$

The sign in (36) depends on the detector convention. This local result assumes linear mechanical dynamics, not nonlinear gas compression. Displacement amplitude and phase errors bias stroke and resonance control differently.

Fig. 24 shows HOGI displacement reconstruction and peak-based stroke control [42]. The stroke PI adjusts SPWM amplitude at a prescribed frequency; resonance tracking is a separate loop [43].

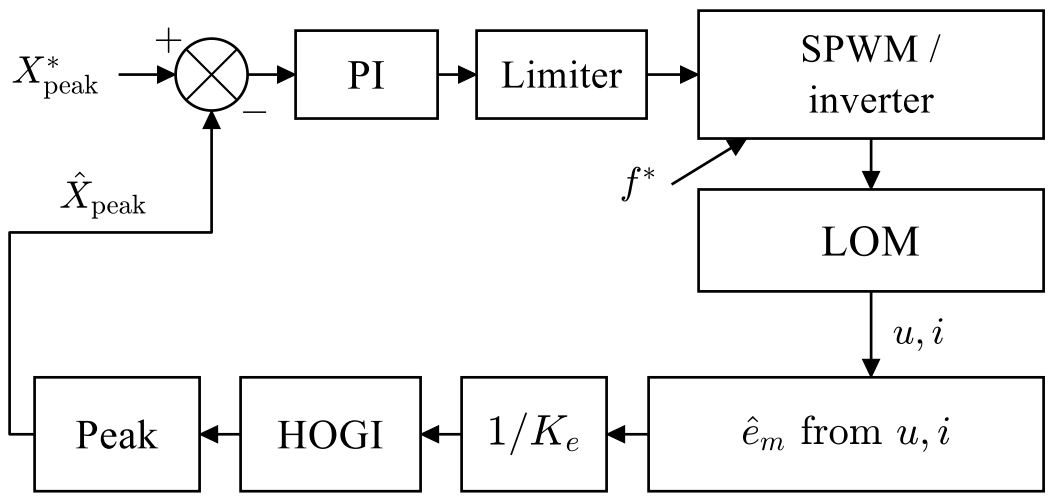

Fig. 24. HOGI-based closed-loop stroke regulation of an LOM, adapted from [42, Fig. 5]. The specified excitation frequency is supplied to the SPWM generator; resonance-frequency tracking is a separate function.

### *D. Observer–Controller Interaction and Stability*

Fixed-frequency GI stability does not establish complete-drive stability. Flux/phase observation, current feedback and motion interact through the control loop. Projection-vector analysis [26], [38] and the unified flux-vector control design in [98] provide useful frameworks.

Evaluation should include motoring and regenerative operating points, inverter and computational delay, current-loop bandwidth, adaptive update rates and parameter uncertainty. Resonant/current-regulator dynamics [48], [99] are also relevant to coordinated design.

## VI. DISCUSSION AND CONCLUSION

The review distinguishes frequency-selective integration from the physical information needed to reconstruct machine states. GIs with identical steady-state exactness can differ in bias recovery, harmonic response and transient behavior. The choice depends on the target flux, excitation, available model information, and closed-loop objectives; higher order alone does not guarantee superior performance.

1) Physics-Oriented Flux Reconstruction: Different drives require rotor, active, or motion-induced flux rather than total stator flux alone. As illustrated in Fig. 25, a fixed-parameter GI can be paired with a dynamically matched compensation channel, avoiding direct current differentiation. This is an illustrative design principle under consistent initial conditions and accurate models, not a claim of a new validated observer. Future work should examine dynamic reconstruction of these target fluxes and selectively retain physically meaningful harmonics for torque and motion estimation.

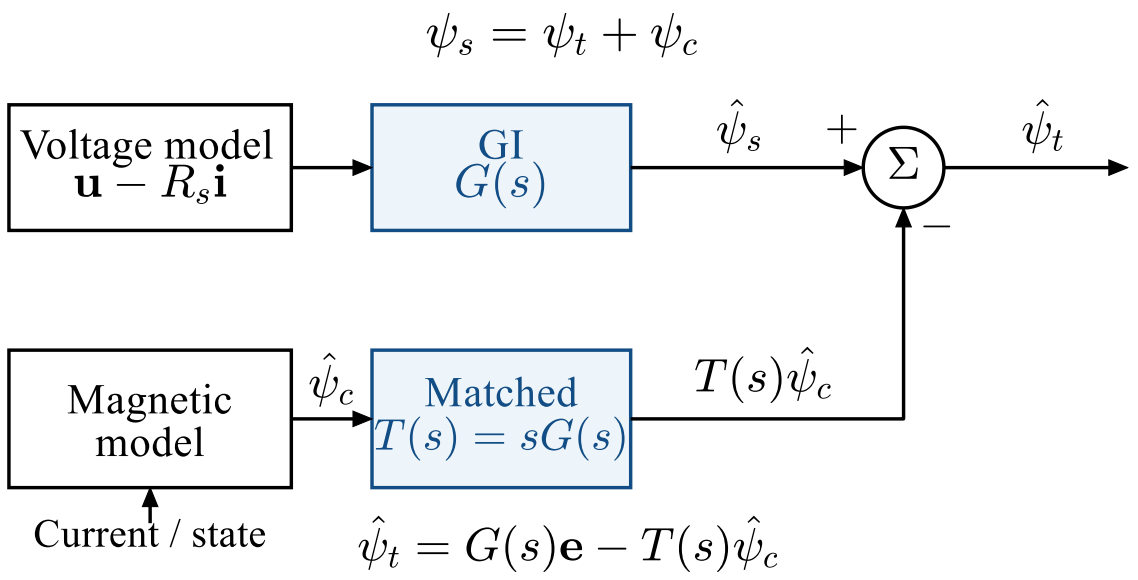

Fig. 25. Physics-oriented flux reconstruction using dynamically matched magnetic-model compensation (illustrative fixed-parameter GI).

2) Generalized Integration of Dynamic Magnetic States: Actual magnetic trajectories change with excitation, load, speed, saturation and coupling. Exact integration at a nominal frequency does not guarantee transient accuracy. Nonlinear flux maps, differential inductance, and frequency-dependent magnetic models should be embedded in GI-based observers. Recent saturation-aware SynRM and electrically excited machine observers [75]–[76], [100], and vector-magnetic-circuit active-flux estimation [101] motivate research on separating integration errors from true electromagnetic dynamics.

3) Observability-Aware Multisource State Estimation: Fundamental-wave voltage models provide limited information with weak excitation. Higher GI order cannot restore unobservable states. Current models, high-frequency injection, magnetic saliency, and mechanical information can complement the voltage channel. GI-assisted separation of fundamental and injected responses [71]–[72] motivates adaptive information fusion that respects the operating-point-dependent observability of the required state.

4) Integrated Observer and Drive Control Design: Observer tuning should be guided by physical state sensitivity and control requirements rather than flux-error magnitude alone. Position, speed, torque, thrust, stroke, and resonance have distinct error paths, as illustrated in Fig. 22. Coordinated design of GI dynamics, state mapping, frequency adaptation and the controller, including discrete-time constraints [50], [98], offers a route toward reliable machine-drive performance.

## REFERENCES

[1] I. Takahashi and T. Noguchi, “A new quick-response and high-efficiency control strategy of an induction motor,” IEEE Trans. Ind. Appl., vol. IA-22, no. 5, pp. 820–827, 1986. doi: 10.1109/TIA.1986.4504799.

[2] M. Depenbrock, “Direct self-control (DSC) of inverter-fed induction machine,” IEEE Trans. Power Electron., vol. 3, no. 4, pp. 420–429, 1988. doi: 10.1109/63.17963.

[3] J. Holtz, “Sensorless control of induction motor drives,” Proc. IEEE, vol. 90, no. 8, pp. 1359–1394, 2002. doi: 10.1109/JPROC.2002.800726.

[4] J. Holtz, “Sensorless control of induction machines—with or without signal injection?” IEEE Trans. Ind. Electron., vol. 53, no. 1, pp. 7–30, 2006. doi: 10.1109/TIE.2005.862324.

[5] G. Wang, M. Valla, and J. Solsona, “Position sensorless permanent magnet synchronous machine drives—A review,” IEEE Trans. Ind. Electron., vol. 67, no. 7, pp. 5830–5842, Jul. 2020.

[6] P. P. Acarnley and J. F. Watson, “Review of position-sensorless operation of brushless permanent-magnet machines,” IEEE Trans. Ind. Electron., vol. 53, no. 2, pp. 352–362, Apr. 2006.

[7] Y. Jiang, W. Xu, C. Mu, and Y. Liu, “Improved deadbeat predictive current control combined sliding mode strategy for PMSM drive system,” IEEE Trans. Veh. Technol., vol. 67, no. 1, pp. 251–263, Jan. 2018, doi: 10.1109/TVT.2017.2752778.

[8] J. Hu and B. Wu, “New integration algorithms for estimating motor flux over a wide speed range,” IEEE Trans. Power Electron., vol. 13, no. 5, pp. 969–977, 1998. doi: 10.1109/63.712323.

[9] M.-H. Shin, D.-S. Hyun, S.-B. Cho, and S.-Y. Choe, “An improved stator flux estimation for speed sensorless stator flux orientation control of induction motors,” IEEE Trans. Power Electron., vol. 15, no. 2, pp. 312–318, 2000. doi: 10.1109/63.838104.

[10] J. Holtz and J. Quan, “Sensorless vector control of induction motors at very low speed using a nonlinear inverter model and parameter identification,” IEEE Trans. Ind. Appl., vol. 38, no. 4, pp. 1087–1095, 2002.

[11] J. Holtz and J. Quan, “Drift- and parameter-compensated flux estimator for persistent zero-stator-frequency operation of sensorless-controlled induction motors,” IEEE Trans. Ind. Appl., vol. 39, pp. 1052–1060, 2003. doi: 10.1109/TIA.2003.813726.

[12] M. Ciobotaru, R. Teodorescu, and F. Blaabjerg, “A new single-phase PLL structure based on second order generalized integrator,” in Proc. IEEE PESC, Jun. 2006, pp. 1–7.

[13] Z. Xin, X. Wang, Z. Qin, M. Lu, P. C. Loh, and F. Blaabjerg, “An improved second-order generalized integrator based quadrature signal generator,” IEEE Trans. Power Electron., vol. 31, no. 12, pp. 8068–8073, Dec. 2016.

[14] R. Zhao, Z. Xin, P. C. Loh, and F. Blaabjerg, “A novel flux estimator based on multiple second-order generalized integrators and frequency-locked loop for induction motor drives,” IEEE Trans. Power Electron., vol. 32, no. 8, pp. 6286–6296, 2017. doi: 10.1109/TPEL.2016.2620428.

[15] Z. Xin, R. Zhao, F. Blaabjerg, L. Zhang, and P. C. Loh, “An improved flux observer for field-oriented control of induction motors based on dual second-order generalized integrator frequency-locked loop,” IEEE J. Emerg. Sel. Topics Power Electron., vol. 5, no. 1, pp. 513–525, 2017. doi: 10.1109/JESTPE.2016.2623668.

[16] W. Xu, Y. Jiang, C. Mu, and F. Blaabjerg, “Improved nonlinear flux observer-based second-order SOIFO for PMSM sensorless control,” IEEE Trans. Power Electron., vol. 34, no. 1, pp. 565–579, Jan. 2019, doi: 10.1109/TPEL.2018.2822769.

[17] Y. Jiang, W. Xu, C. Mu, J. Zhu, and R. Dian, “An improved third-order generalized integral flux observer for sensorless drive of PMSMs,” IEEE Trans. Ind. Electron., vol. 66, no. 12, pp. 9149–9160, Dec. 2019, doi: 10.1109/TIE.2018.2889627.

[18] Y. Zhang, Z. Yin, F. Gao, and J. Liu, “Research on Anti-DC Bias and High-Order Harmonics of a Fifth-Order Flux Observer for IPMSM Sensorless Drive,” IEEE Trans. Ind. Electron., vol. 69, pp. 3393–3406, 2022.

[19] K. Zhao, B. Song, X. Tang, and X. Zhou, “Second-order complex-coefficient flux observer with stator resistance estimation for induction motor sensorless drives,” Machines, vol. 13, no. 9, Art. no. 845, 2025. doi: 10.3390/machines13090845.

[20] J. Wang, K. Hu, Y. Bo, F. Wang, and J. Rodriguez, “Position sensorless control strategy based on an enhanced high order generalized integrator flux observer for PMSM drives,” IEEE Trans. Power Electron., vol. 39, no. 10, pp. 12910–12924, 2024. doi: 10.1109/TPEL.2024.3425451.

[21] R. Dian, J. Zhang, and Y. Jiang, “Improved MOGIFO-based flux observation strategy for PMSM sensorless drives,” IEEE Access, vol. 12, pp. 28475–28483, 2024, doi: 10.1109/ACCESS.2024.3368036.

[22] S. Cheng, H. Wang, and Y. Jiang, “Improved orthogonal flux corrector-based rotor flux estimation in PMSM sensorless control,” Prog. Electromagn. Res. Lett., vol. 121, pp. 57–63, 2024, doi: 10.2528/PIERL24022801.

[23] J. Zhang, F. Cui, Y. Jiang, R. Dian, Z. Liu, H. Qian, Z. Liu, X. Wu, and X. Huang, “Application of an improved NLGIFO-based flux observer in DTP-CPMSM sensorless drives,” IEEE Trans. Transport. Electrific., vol. 12, no. 2, pp. 3418–3431, 2026, doi: 10.1109/TTE.2026.3654637.

[24] W. He, X. Wu, and J. Chen, “Optimization design of PMSM sensorless control using generalized integrator,” IEEE Trans. Ind. Electron., vol. 71, no. 8, pp. 8625–8634, 2024. doi: 10.1109/TIE.2023.3317862.

[25] X. Zhang, J. Zhu, Z. Zheng, H. Liu, Y. Xue, F. Wan, and X. Wu, “Sensorless control of PMSM based on fifth-order generalized integral flux observer and extended state observer-based phase-locked loop,” IEEE Trans. Power Electron., vol. 40, no. 4, pp. 5080–5093, 2025. doi: 10.1109/TPEL.2024.3521421.

[26] A. Varatharajan, G. Pellegrino, E. Armando, and M. Hinkkanen, “Sensorless synchronous motor drives: A review of flux observer-based position estimation schemes using the projection vector framework,” IEEE Trans. Power Electron., vol. 36, no. 7, pp. 8171–8180, 2021. doi: 10.1109/TPEL.2020.3048922.

[27] Z. Zhang, “Sensorless back EMF based control of synchronous PM and reluctance motor drives—A review,” IEEE Trans. Power Electron., vol. 37, no. 9, pp. 10290–10305, 2022. doi: 10.1109/TPEL.2022.3162963.

[28] J. Chen, X. Yuan, F. Blaabjerg, and C. H. T. Lee, “Overview of fundamental frequency sensorless algorithms for AC motors: A unified perspective,” IEEE J. Emerg. Sel. Topics Power Electron., vol. 11, no. 1, pp. 915–931, 2023. doi: 10.1109/JESTPE.2022.3194520.

[29] I. Boldea, A.-A. Popa, and F. Blaabjerg, “Active flux based advanced encoderless AC drives: A tutorial review,” IEEE Trans. Power Electron., vol. 39, no. 10, pp. 13510–13523, 2024. doi: 10.1109/TPEL.2024.3405073.

[30] H. Wang, Y. Yang, X. Ge, Y. Zuo, Y. Yue, and S. Li, “PLL- and FLL-Based Speed Estimation Schemes for Speed-Sensorless Control of Induction Motor Drives: Review and New Attempts,” IEEE Trans. Power Electron., vol. 37, pp. 3334–3356, 2022.

[31] G. Pellegrino, P. Guglielmi, E. Armando, and R. I. Bojoi, “Self-Commissioning Algorithm for Inverter Nonlinearity Compensation in Sensorless Induction Motor Drives,” IEEE Trans. Ind. Appl., vol. 46, pp. 1416–1424, 2010.

[32] V. Vasic, S. N. Vukosavic, and E. Levi, “A stator resistance estimation scheme for speed sensorless rotor flux oriented induction motor drives,” IEEE Trans. Energy Convers., vol. 18, pp. 476–483, 2003.

[33] J. Chen and J. Huang, “Stable Simultaneous Stator and Rotor Resistances Identification for Speed Sensorless IM Drives: Review and New Results,” IEEE Trans. Power Electron., vol. 33, pp. 8695–8709, 2018.

[34] M. Hinkkanen and J. Luomi, “Modified integrator for voltage model flux estimation of induction motors,” IEEE Trans. Ind. Electron., vol. 50, pp. 818–820, 2003.

[35] G.-J. Jo and J.-W. Choi, “Rotor Flux Estimator Design with Offset Extractor for Sensorless-Driven Induction Motors,” IEEE Trans. Power Electron., vol. 37, pp. 4497–4510, 2022.

[36] C. Lascu, I. Boldea, and F. Blaabjerg, “A modified direct torque control for induction motor sensorless drive,” IEEE Trans. Ind. Appl., vol. 36, pp. 122–130, 2000.

[37] J. Lee, J. Hong, K. Nam, R. Ortega, L. Praly, and A. Astolfi, “Sensorless control of surface-mount permanent-magnet synchronous motors based on a nonlinear observer,” IEEE Trans. Power Electron., vol. 25, no. 2, pp. 290–297, 2010. doi: 10.1109/TPEL.2009.2025276.

[38] M. Hinkkanen, S. E. Saarakkala, H. A. A. Awan, E. Mölsä, and T. Tuovinen, “Observers for Sensorless Synchronous Motor Drives: Framework for Design and Analysis,” IEEE Trans. Ind. Appl., vol. 54, no. 6, pp. 6090–6100, 2018.

[39] A. Piippo, M. Hinkkanen, and J. Luomi, “Analysis of an adaptive observer for sensorless control of interior permanent magnet synchronous motors,” IEEE Trans. Ind. Electron., vol. 55, no. 2, pp. 570–576, Aug. 2008.

[40] X. Hao and Y. Luo, “Research on TOGI-EFLL flux observer for IPMSM sensorless control,” IET Power Electron., vol. 17, no. 14, pp. 1806–1819, 2024. doi: 10.1049/pel2.12735.

[41] Z. Wang, C. Luo, X. Jia, and Z. Xing, “The fourth order flux observer with in-loop filter for permanent magnet synchronous motor sensorless control,” IET Electr. Power Appl., vol. 18, no. 11, pp. 1421–1434, 2024. doi: 10.1049/elp2.12489.

[42] G. Liao, K. Liao, W. Xu, J. Ge, and M. Zhang, “Improved position sensorless piston stroke control for linear oscillatory machine based on high-order generalized integrator,” Trans. China Electrotech. Soc., vol. 40, no. 8, pp. 2477–2487, 2025 (in Chinese). doi: 10.19595/j.cnki.1000–6753.tces.240479.

[43] K. Liao, W. Xu, J. Ge, A. K. Junejo, and I. Boldea, “Sensorless resonant frequency tracking control of LOM based on linear super-twisting sliding mode observer with FOGI,” IEEE Trans. Ind. Electron., vol. 72, no. 7, pp. 6731–6741, 2025. doi: 10.1109/TIE.2024.3508076.

[44] S. Wang et al., “Flux observer based on enhanced second-order generalized integrator with limit cycle oscillator for sensorless PMSM drives,” IEEE Trans. Power Electron., vol. 38, no. 12, pp. 15982–15995, 2023. doi: 10.1109/TPEL.2023.3314009.

[45] P. Rodríguez et al., “Multiresonant frequency-locked loop for grid synchronization of power converters under distorted grid conditions,” IEEE Trans. Ind. Electron., vol. 58, no. 1, pp. 127–138, Jan. 2011.

[46] Y. Park and S.-K. Sul, “Sensorless control method for PMSM based on frequency-adaptive disturbance observer,” IEEE J. Emerg. Sel. Topics Power Electron., vol. 2, no. 2, pp. 143–151, Jun. 2014.

[47] J. Choi, K. Nam, A. A. Bobtsov, A. Pyrkin, and R. Ortega, “Robust adaptive sensorless control for permanent-magnet synchronous motors,” IEEE Trans. Power Electron., vol. 32, no. 5, pp. 3989–3997, May 2017.

[48] F. Briz, M. W. Degner, and R. D. Lorenz, “Analysis and design of current regulators using complex vectors,” IEEE Trans. Ind. Appl., vol. 36, no. 3, pp. 817–825, May/Jun. 2000.

[49] G. Wang, Z. Li, G. Zhang, Y. Yu, and D. Xu, “Quadrature PLL-Based High-Order Sliding-Mode Observer for IPMSM Sensorless Control with Online MTPA Control Strategy,” IEEE Trans. Energy Convers., vol. 28, pp. 214–224, 2013.

[50] M. Su, Z. Li, H. Dan, J. Li, F. Zhou, Y. Sun, M. Rivera, and P. Wheeler, “Discrete-time nonlinear flux observer for sensorless SPMSM drives with low carrier ratios,” IEEE Trans. Power Electron., vol. 41, no. 9, pp. 15110–15120, Sep. 2026, doi: 10.1109/TPEL.2026.3687870.

[51] I. Boldea, M. C. Paicu, and G. D. Andreescu, “Active flux concept for motion-sensorless unified AC drives,” IEEE Trans. Power Electron., vol. 23, no. 5, pp. 2612–2618, Sep. 2008.

[52] Z. T. Tir, O. Kowalska, H. Ahmed, and A. Houari, “Adaptive High Gain Observer Based MRAS for Sensorless Induction Motor Drives,” IEEE Trans. Ind. Electron., vol. 71, pp. 271–281, 2024.

[53] C. Canudas de Wit, A. Youssef, J.-P. Barbot, P. Martin, and F. Malrait, “Observability conditions of induction motors at low frequencies,” in Proc. 39th IEEE Conf. Decision Control, vol. 3, pp. 2044–2049, 2000. doi: 10.1109/CDC.2000.914093.

[54] M. W. Degner and R. D. Lorenz, “Position estimation in induction machines utilizing rotor bar slot harmonics and carrier-frequency signal injection,” IEEE Trans. Ind. Appl., vol. 36, no. 3, pp. 736–742, May-Jun. 2000.

[55] J. I. Ha and S. K. Sul, “Sensorless field orientation control of an induction machine by high-frequency signal injection,” IEEE Trans. Ind. Appl., vol. 35, no. 1, pp. 45–51, Jan./Feb. 1999.

[56] M. S. Zaky and M. K. Metwaly, “Sensorless Torque/Speed Control of Induction Motor Drives at Zero and Low Frequencies with Stator and Rotor Resistance Estimations,” IEEE J. Emerg. Sel. Topics Power Electron., vol. 4, pp. 1416–1429, 2016.

[57] J. Liu, T. A. Nondahl, P. B. Schmidt, S. Royak, and M. Harbaugh, “Rotor position estimation for synchronous machines based on equivalent EMF,” IEEE Trans. Ind. Appl., vol. 47, no. 3, pp. 1310–1318, May/Jun. 2011.

[58] Z. Chen, M. Tomita, S. Doki, and S. Okuma, “An extended electromotive force model for sensorless control of interior permanent-magnet synchronous motors,” IEEE Trans. Ind. Electron., vol. 50, no. 2, pp. 288–295, Apr. 2003.

[59] S. Morimoto, K. Kawamoto, M. Sanada, and Y. Takeda, “Sensorless control strategy for salient-pole PMSM based on extended EMF in rotating reference frame,” IEEE Trans. Ind. Appl., vol. 38, no. 4, pp. 1054–1061, Jul./Aug. 2002.

[60] R. Ortega, L. Praly and A. Astolfi, “Estimation of rotor position and speed of permanent magnet synchronous motors with guaranteed stability,” IEEE Trans. Control Syst. Technol., vol. 19, no. 3, pp. 601–614, May 2011.

[61] S. Po-ngam and S. Sangwongwanich, “Stability and dynamic performance improvement of adaptive full-order observers for sensorless PMSM drive,” IEEE Trans. Power Electron., vol. 27, no. 2, pp. 588–600, Feb. 2012.

[62] S. Bolognani, R. Oboe, and M. Zigliotto, “Sensorless full-digital PMSM drive with EKF estimation of speed and rotor position,” IEEE Trans. Ind. Electron., vol. 46, no. 1, pp. 184–191, Feb. 1999.

[63] S. Morimoto, M. Sanada, and Y. Takeda, “Mechanical sensorless drives of IPMSM with online parameter identification,” IEEE Trans. Ind. Appl., vol. 42, no. 5, pp. 1241–1248, Sep./Oct. 2006.

[64] A. Piippo, M. Hinkkanen, and J. Luomi, “Adaptation of motor parameters in sensorless PMSM drives,” IEEE Trans. Ind. Appl., vol. 45, no. 1, pp. 203–212, Jan./Feb. 2009.

[65] Y. Inoue, Y. Kawaguchi, S. Morimoto, and M. Sanada, “Performance Improvement of Sensorless IPMSM Drives in a Low-Speed Region Using Online Parameter Identification,” IEEE Trans. Ind. Appl., vol. 47, no. 2, pp. 798–804, 2011.

[66] J. H. Jang, S. K. Sul, J. I. Ha, K. Ide, and M. Sawamura, “Sensorless drive of surface-mounted permanent-magnet motor by high-frequency signal injection based on magnetic saliency,” IEEE Trans. Ind. Appl., vol. 39, no. 4, pp. 1031–1039, Jul. 2003.

[67] R. Mizutani, T. Takeshita, and N. Matsui, “Current model-based sensorless drives of salient-pole PMSM at low speed and standstill,” IEEE Trans. Ind. Appl., vol. 34, no. 4, pp. 841–846, Jul./Aug. 1998.

[68] A. Piippo, M. Hinkkanen, and J. Luomi, “Sensorless control of PMSM drives using a combination of voltage model and HF signal injection,” in Proc. Conf. Rec. IEEE IAS Annu. Meeting, 2004, pp. 964–970.

[69] J. X. Shen and S. Iwasaki, “Sensorless control of ultra high-speed PM brushless motor using PLL and third harmonic back EMF,” IEEE Trans. Ind. Electron., vol. 53, no. 2, pp. 421–428, Apr. 2006.

[70] J. X. Shen, Z. Q. Zhu, and D. Howe, “Sensorless flux-weakening control of permanent-magnet brushless machines using third harmonic back EMF,” IEEE Trans. Ind. Appl., vol. 40, no. 6, pp. 1629–1636, Nov. 2004.

[71] H. Wang, K. Yu, C. Zhao, Y. Zuo, J. Zhu, and C. H. T. Lee, “Seamless sensorless control for IPMSM operating in full speed range,” IEEE Trans. Power Electron., vol. 41, no. 4, pp. 4492–4497, Apr. 2026, doi: 10.1109/TPEL.2025.3628716.

[72] Y. Zhang, Z. Yin, F. Gao, and J. Liu, “IPMSM unified full-speed domain sensorless control based on generalized integral resonance extended state observer with adaptive bandwidth,” IEEE Trans. Power Electron., vol. 41, no. 6, pp. 9025–9046, Jun. 2026, doi: 10.1109/TPEL.2025.3648207.

[73] R. Jin, J. Chen, P. Hu, and J. Li, “Optimizing sensorless control in PMSM based on the SOGIFO-X flux observer algorithm,” Sensors, vol. 24, no. 3, Art. no. 817, 2024. doi: 10.3390/s24030817.

[74] A. Varatharajan and G. Pellegrino, “Sensorless Synchronous Reluctance Motor Drives: A General Adaptive Projection Vector Approach for Position Estimation,” IEEE Trans. Ind. Appl., vol. 56, no. 2, pp. 1495–1504, 2020.

[75] F. Gao et al., “Robust sensorless control of synchronous reluctance motor based on PDSH-KF considering dynamic magnetic saturation effect,” IEEE Trans. Energy Convers., vol. 39, no. 4, pp. 2605–2620, Dec. 2024, doi: 10.1109/TEC.2024.3398349.

[76] B. Li et al., “Sensorless control of SynRM considering magnetic saturation and coupling effects based on decoupled auxiliary model,” IEEE Trans. Power Electron., early access, Aug. 11, 2026, doi: 10.1109/TPEL.2026.3722859.

[77] B. Li, S. Li, S. Jin, J. Zou, and Y. Xu, “Sensorless fault-tolerant control for DTP-SynRM under open-circuit fault via hybrid SOGI–FLL-based flux observer,” IEEE J. Emerg. Sel. Topics Power Electron., vol. 14, no. 3, pp. 3353–3365, 2026. doi: 10.1109/JESTPE.2025.3626304.

[78] P. Landsmann, R. Kennel, H. W. De Kock, and M. J. Kamper, “Fundamental saliency based encoderless control for reluctance synchronous machines,” 19th International Conference on Electrical Machines, ICEM 2010, 2010.

[79] S. C. Agarlita, I. Boldea, and F. Blaabjerg, “High-frequency-injection-assisted ’active-flux’-based sensorless vector control of reluctance synchronous motors, with experiments from zero speed,” IEEE Trans. Ind. Appl., vol. 48, no. 6, pp. 1931–1939, 2012.

[80] M. Schroedl and P. Weinmeier, “Sensorless control of reluctance machines at arbitrary operating conditions including standstill,” IEEE Trans. Power Electron., vol. 9, no. 2, pp. 225–231, 1994.

[81] D. Wang, K. Lu, and P. O. Rasmussen, “Improved closed-loop flux observer based sensorless control against system oscillation for synchronous reluctance machine drives,” IEEE Trans. Power Electron., vol. 34, no. 5, pp. 4593–4602, May 2019.

[82] A. Yousefi-Talouki, P. Pescetto, and G. Pellegrino, “Sensorless Direct Flux Vector Control of Synchronous Reluctance Motors Including Standstill, MTPA, and Flux Weakening,” IEEE Trans. Ind. Appl., vol. 53, no. 4, pp. 3598–3608, 2017.

[83] A. Varatharajan, P. Pescetto, and G. Pellegrino, “Sensorless Synchronous Reluctance Motor Drives: A Full-Speed Scheme using Finite-Control-Set MPC in a Projection Vector Framework,” IEEE Trans. Ind. Appl., vol. 56, no. 4, pp. 3809–3818, 2020.

[84] W. Xu, X. Li, K. Liao, et al., “Overview of linear oscillatory machines: topology and application,” Trans. China Electrotech. Soc., vol. 37, no. 21, pp. 5377–5401, 2022 (in Chinese).

[85] I. Boldea, L. N. Tutelea, and A. Popa, “Linear oscillatory electric motor/generators: An overview,” in Proc. 13th Int. Symp. Linear Drives Ind. Appl. (LDIA), Wuhan, China, 2021, pp. 1–7.

[86] J. Zhang, Y. Chang, Y. Niu, et al., “Study on self-sensing technique of linear refrigerator compressor’s piston displacement,” J. Xi’an Jiaotong Univ., vol. 41, no. 9, pp. 1049–1052, 1065, 2007 (in Chinese).

[87] T. W. Chun, J. R. Ahn, H. H. Lee, et al., “A novel strategy of efficiency control for a linear compressor system driven by a PWM inverter,” IEEE Trans. Ind. Electron., vol. 55, no. 1, pp. 296–301, 2008.

[88] J. K. Son, T. W. Chun, H. H. Lee, et al., “Method of estimating precise piston stroke of linear compressor driven by PWM inverter,” in Proc. 16th Int. Power Electron. Motion Control Conf. Expo., Antalya, Turkey, 2014, pp. 673–678.

[89] K. Liao, W. Xu, L. Bai, et al., “Improved position sensorless piston stroke control method for linear oscillatory machine via an hybrid terminal sliding-mode observer,” IEEE Trans. Power Electron., vol. 37, no. 12, pp. 14186–14197, 2022.

[90] W. Xu, K. Liao, Q. Wang, et al., “A stroke estimation method for linear oscillatory machine using an improved sliding mode observer,” IEEE Trans. Ind. Appl., vol. 58, no. 6, pp. 7286–7296, 2022.

[91] M. Abaass, W. Xu, K. Liao, A. K. Junejo, and L. Liang, “Position sensorless control for LOM based on double power sliding mode observer with third-order generalized integrator,” IEEE Trans. Ind. Appl., vol. 62, no. 2, pp. 2710–2722, 2026, doi: 10.1109/TIA.2025.3618224.

[92] K. Liao, W. Xu, J. Ge, et al., “Improved position sensorless resonant frequency tracking control method for linear oscillatory machine,” IEEE Trans. Ind. Electron., vol. 71, no. 4, pp. 4038–4048, 2024.

[93] G. Wang, R. Yang, and D. Xu, “DSP-based control of sensorless IPMSM drives for wide-speed-range operation,” IEEE Trans. Ind. Electron., vol. 60, no. 2, pp. 720–727, Feb. 2013.

[94] M. Pacas, “Sensorless drives in industrial applications,” IEEE Ind. Electron. Mag., vol. 5, no. 2, pp. 16–23, Jun. 2011.

[95] B. H. Bae, S.-K. Sul, J.-H. Kwon, and J.-S. Byeon, “Implementation of sensorless vector control for super-high-speed PMSM of turbo-compressor,” IEEE Trans. Ind. Appl., vol. 39, no. 3, pp. 811–818, 2003. doi: 10.1109/TIA.2003.810658.

[96] I. Boldea, M. C. Paicu, G. Andreescu, and F. Blaabjerg, ““Active Flux” DTFC-SVM Sensorless Control of IPMSM,” IEEE Trans. Energy Convers., vol. 24, no. 2, pp. 314–322, 2009.

[97] G. Foo and M. F. Rahman, “Sensorless direct torque and flux-controlled IPM synchronous motor drive at very low speed without signal injection,” IEEE Trans. Ind. Electron., vol. 57, no. 1, pp. 395–403, Jan. 2010.

[98] L. Tiitinen, M. Hinkkanen, and L. Harnefors, “Design framework for sensorless control of synchronous machine drives,” IEEE Trans. Ind. Electron., vol. 72, no. 2, pp. 1379–1390, Feb. 2025, doi: 10.1109/TIE.2024.3429650.

[99] D. G. Holmes, T. A. Lipo, B. P. McGrath, and W. Y. Kong, “Optimized design of stationary frame three phase AC current regulators,” IEEE Trans. Power Electron., vol. 24, no. 11, pp. 2417–2426, Nov. 2009.

[100] Y. Pang, J. M. Knežević, D. Glose, and C. M. Hackl, “Sensorless control of electrically excited synchronous machines considering magnetic saturation and flux linkage dynamics for automotive applications,” IEEE Trans. Ind. Electron., vol. 71, no. 1, pp. 104–114, Jan. 2024, doi: 10.1109/TIE.2023.3245202.

[101] Y. Ling, Y. Zhou, J. Zhou, R. Yao, and Y. Xu, “Vector-magnetic-circuit-theory-based active flux observer for accurate sensorless PMSM control,” IEEE Trans. Transport. Electrific., early access, Sep. 3, 2026, doi: 10.1109/TTE.2026.3730072.